\documentclass[conference]{IEEEtran}
\usepackage{float}
\usepackage{placeins}
\usepackage{stfloats}
\IEEEoverridecommandlockouts

\newcommand{\blue}[1]{{\textcolor[rgb]{0,0,0}{#1}}}
\long\def\gblue#1{{\color[rgb]{0,0,0}#1}}

\newcommand{\gray}[1]{}

\newcommand{\orange}[1]{{\textcolor[rgb]{0,0,0}{#1}}}

\usepackage{tikz}

\IEEEaftertitletext{\vspace{-0.5\baselineskip}}
\usepackage{amsthm}
\usepackage{amsmath,amssymb,amsfonts}
\usepackage{algorithmicx}
\usepackage{algcompatible}
\usepackage[ruled,vlined,linesnumbered]{algorithm2e}
\usepackage{graphicx}
\usepackage{textcomp}
\usepackage{xcolor}
\usepackage{tabularx}
\usepackage{array}
\usepackage{soul}
\usetikzlibrary{arrows.meta,positioning,fit,shapes.geometric,calc}
\usepackage{subcaption} %

\usepackage{cite}
\usepackage{etoolbox}
\makeatletter
\newcommand{\revisionbibcolor}[1]{%
  \normalcolor
  \ifstrequal{#1}{nachmani2016learning}{\color[rgb]{0,0,0}}{}%
  \ifstrequal{#1}{nachmani2018deep}{\color[rgb]{0,0,0}}{}%
}
\pretocmd{\@bibitem}{\revisionbibcolor{#1}}{}{}
\pretocmd{\@lbibitem}{\revisionbibcolor{#2}}{}{}
\makeatother

\usepackage{url}

\newtheorem{remark}{Remark}

\theoremstyle{definition} %
\newtheorem{definition}{Definition}

\usepackage{etoolbox}
\makeatletter
\patchcmd{\thebibliography}{\section*{\refname}}{%
  \section*{\refname}\vspace{-0.8em}%
}{}{}
\makeatother
\begin{document}

\title{
\gblue{GNN-Guided Ordered-Statistics Decoding with MCTS-Based MRB Refinement}
}

\author{
Yuan Tian, %
Chentao Yue, %
Peng Cheng, %
Yijie Gao, %
Gaoyang Pang, \\ %
Branka Vucetic, \emph{Life Fellow, IEEE}, 
and Yonghui Li, \emph{Fellow, IEEE}
\thanks{Yuan Tian, Chentao Yue, Gaoyang Pang, Branka Vucetic, and Yonghui Li are with the School of Electrical and Computer Engineering, The University of Sydney, Sydney, NSW 2006, Australia (e-mail: \{yuan.tian1, chentao.yue, gaoyang.pang, branka.vucetic, yonghui.li\}@sydney.edu.au). Peng Cheng and Yijie Gao are with the Department of Computer Science and Information Technology, La Trobe University, Australia (e-mail: \{p.cheng, yijie.gao\}@latrobe.edu.au). \emph{(Corresponding author: Chentao Yue)}}
\thanks{The work of Chentao Yue was supported by ARC DECRA under Grant DE250101332. Code available: https://github.com/1014Tea/MCTS-Decoding.}
}

\maketitle

\begin{abstract}
\gblue{We propose a policy-guided ordered-statistics decoding (Policy-OSD) framework that combines supervised graph neural network (GNN)-guided test error pattern (TEP) traversal with offline Monte Carlo tree search (MCTS)-guided most reliable basis (MRB) refinement to reduce decoding complexity. The framework organizes feasible TEPs into a deterministic tree and replaces conventional Hamming-weight enumeration with policy-guided depth-first traversal. The GNN policy exploits the \gray{}systematic generator matrix and learns branch decisions from reference root-to-target paths. Separately, offline MCTS explores up to two exchanges between MRB and non-MRB positions, using a reward that prioritizes reference-codeword recovery and favors fewer checked TEPs. The exchanges recorded by MCTS are then distilled into a lightweight online MRB selector. The two components are trained independently offline. Experiments on short linear block codes show substantial reductions in checked TEPs with comparable observed block error rate over the evaluated signal-to-noise ratio (SNR) ranges. \gray{}\blue{Decoding-time comparisons, accounting for neural-inference overhead, demonstrate considerable gains in the low-to-medium SNR region.}}
\end{abstract}

\begin{IEEEkeywords}
\gblue{Linear block codes, ordered statistics decoding, Monte Carlo tree search, most reliable basis refinement, test error patterns, graph neural networks.}
\end{IEEEkeywords}

\vspace{-0.2em}

\section{Introduction}
The increasing demand for ultra-reliable low-latency communications (URLLC) in 5G and future 6G networks requires channel coding schemes that provide strong finite-blocklength reliability under stringent latency and computational constraints~\cite{chen20235g,shirvanimoghaddam2018short}. Short and medium-length linear block codes are particularly relevant in this regime because both the transmission blocklength and the allowable decoding delay are limited. Similar requirements arise in telemetry, satellite, and space communication links, where strong forward-error correction is needed to maintain reliable communication under a limited link margin~\cite{ccsds1310b5,divsalar1995turbo,divsalar1995lowrate}. \gray{}

Belief-propagation (BP) decoding is attractive because of its low complexity and highly parallel message-passing structure. It performs well for long sparse-graph codes, but its performance can deteriorate for short or dense linear block codes. Maximum-likelihood decoding (MLD), on the other hand, provides the optimal block error rate (BLER) performance but has exponential complexity in the message length and is therefore impractical for online decoding. This leaves a substantial gap between low-complexity iterative decoding and computationally prohibitive optimal decoding.

Ordered statistics decoding (OSD) provides a practical approach to bridging this gap. By applying test error patterns (TEPs) to the most reliable basis (MRB), i.e., the $k$ most reliable independent bit positions, and re-encoding them through the generator matrix, OSD can achieve near-MLD performance for short and medium-length codes~\cite{Fossorier1995OSD,fossorier1996computationally,yue2021revisit}. OSD applies universally to any linear block code without requiring code-specific algebraic structure.
 However, its complexity increases rapidly with the decoding order, i.e., the maximum Hamming weight of the searched TEPs\gray{}. This issue becomes particularly important for low-rate codes because their large minimum distance requires a high decoding order for near-MLD performance~\cite{Fossorier1995OSD}.

In OSD, the number of checked candidates depends jointly on the selected MRB and the TEP visiting order. Conventional OSD determines both choices from channel reliability alone, through reliability ordering and Hamming-weight enumeration, without exploiting the code structure or accounting for the resulting search cost.

\vspace{-0.2em}
\subsection{Related Work}
\vspace{-0.2em}
\gray{}

\subsubsection{Learning-Aided Iterative Decoding}
To mitigate the performance loss of BP decoding on short and dense linear block codes, neural BP unfolds BP iterations into trainable network layers and learns edge weights, damping factors, or message-update parameters~\orange{\cite{nachmani2016learning,nachmani2018deep,nachmani2022neural}}. Hypernetwork- and pruning-based variants further adapt the message-passing process to the received observation or modify the effective parity-check representation~\cite{nachmani2019hyper}. Decoders based on graph neural networks (GNNs) provide a more general framework for learning structured updates over code graphs~\cite{10278711}, while learning-based code-design methods jointly optimize the code representation and the associated neural decoder~\cite{larue2022neural,dufrene2025learning}.

Despite these improvements, BP-based and graph-message-passing decoders remain constrained by the underlying parity-check graph. For short or dense linear block codes, short cycles induce correlated messages and prevent iterative updates from producing exact posterior information~\cite{shirvanimoghaddam2018short,yue2023efficient}. \gray{} Consequently, a noticeable performance gap to MLD may remain for short BCH codes and other dense linear block codes, motivating universal reliability-based near-MLD decoding approaches such as OSD.

\subsubsection{OSD Complexity Reduction}
A large body of work has reduced OSD complexity by exploiting reliability information and probabilistic properties of the candidate list. Early-stopping criteria terminate decoding once the current best candidate is sufficiently reliable~\cite{yue2022ordered}. Probabilistic skipping and discarding rules avoid TEPs that are unlikely to improve the current solution~\cite{wu2006soft,jin2006probabilistic}. Other methods reduce the effective order, prune the candidate set, or partition the MRB into reliability segments so that promising combinations are processed earlier~\cite{liang2022low,li2024order,yue2019segmentation}. These techniques are effective and complementary to our approach. In particular, segmentation and reliability-aware processing confirm that the TEP visiting order strongly affects the decoding complexity. Nevertheless, \gray{}\blue{their priority rules are prescribed functions of the received reliabilities rather than learned}.

Another related perspective interprets TEP enumeration in OSD as a guessing process, where TEPs are queried in descending likelihood order, in the spirit of noise-guessing decoding~\cite{8437648,9541392}. Following this view, guesswork theory has been applied to OSD to characterize the number of TEP guesses required  and to show that the average number of required guesses can saturate once the decoding order is sufficiently high~\cite{yue2025guesswork}. The resulting guess order is  driven by channel-reliability statistics and does not exploit the sample-dependent post-Gaussian-elimination (GE) generator-matrix structure or the realized decoding cost. Since the candidate metric, code structure, stopping rule, and search state interact, a universally optimal analytical order is difficult to construct. This motivates learning the TEP visiting order from reference paths, so that the learned policy exploits the code structure while remaining compatible with established OSD stopping and pruning rules.

\gblue{Recent work has also refined the construction of the MRB from source information. Semantic OSD (Sem-OSD) fuses a byte-level language-model prior with channel reliability into a bit-level score and uses it for both MRB selection and codeword-candidate scoring~\cite{yue2026semanticorderedstatisticsdecoding}. Such refinement, however, requires a source prior that is unavailable for general payloads. In this paper, the MRB is instead refined using decoder-side information only.}

\subsubsection{Monte Carlo Tree Search in Decoding}
Monte Carlo tree search (MCTS) \gray{}\blue{grows a search tree by balancing} exploration of untried actions against exploitation of actions with high observed returns. It is suited to problems in which no closed-form optimal solution is available and the value of an action is revealed only through the outcomes it leads to. In AlphaGo and its successors, MCTS guided by policy and value networks reached superhuman play in Go, and the visit distributions produced by the search were in turn used as training targets for the policy network~\cite{silver2016mastering,silver2017mastering}. In channel coding, MCTS has been used for anytime decoding of tree codes, approximating maximum-likelihood (ML) sequence decoding with a complexity--performance trade-off controlled by the search budget~\cite{xu2021anytime}, and learning- and search-based methods have been applied to decoding and code construction~\cite{carpi2019reinforcement,liao2022construction,huang2020ai}. The decoders among these works apply search online to each received block, whereas in this paper MCTS is used offline to refine the MRB, and its visit distributions supervise an online selector.

\subsection{Our Approach}
This work extends our earlier conference work on policy-guided TEP search~\cite{tian2025policy} through a graph-based traversal policy trained from target paths and MCTS-guided MRB refinement with a learned online selector.

\gblue{Conventional OSD fixes both the MRB and the TEP enumeration rule before decoding, exposing two distinct sources of complexity. For a fixed MRB, the target TEP, i.e., the TEP that recovers an offline high-order OSD reference codeword, may occur late in the prescribed list even when its weight is within the decoding order. Conversely, a different MRB changes the representation of the same codeword and hence the weight and position of the target TEP. The search cost can therefore be reduced in two complementary ways, by selecting a better MRB and by optimizing the TEP visiting order on the selected MRB.}

\gblue{The two problems call for different tools. Once the reference codeword and MRB of a received block are fixed, its target TEP is unique, so the GNN policy can be trained by direct supervision. Since reliability sorting and GE produce a different systematic generator matrix for each received block, we parameterize the policy by a GNN that operates on this matrix. MRB refinement, in contrast, admits no such label. Many position exchanges are possible, each departing from the reliability ordering of conventional OSD, and it is unclear a priori which of them, if any, brings the target TEP earlier in the enumeration. We therefore run MCTS offline over position exchanges of the MRB, rewarding an exchange by whether OSD on the modified MRB recovers the reference codeword with fewer checked TEPs, and distill the exchanges preferred by MCTS into a lightweight online MRB selector.}

\gblue{ During online decoding, the MRB selector  performs at most two position exchanges, the refined MRB is brought to systematic form by GE, and the pretrained GNN policy guides depth-first TEP traversal. MRB refinement reduces the decoding order required to reach the target TEP, while the GNN policy reduces the number of candidates visited within that order. The two components are trained independently offline and combined online without retraining. We refer to the resulting decoder as policy-guided OSD (Policy-OSD).}

The main contributions of this paper are summarized as follows.
\begin{itemize}
\item We organize all TEPs within the decoding order into a deterministic binary tree containing each feasible TEP exactly once, so that the path from the root to the target TEP is unique and its branch decisions serve directly as supervised labels. A GNN policy represents the sample-dependent systematic generator matrix as a bipartite graph and decides, at each branching node, which subtree to enter first. For a fixed MRB and decoding order, the policy preserves the feasible TEP set and changes its visiting order; early stopping or a finite budget can change the subset actually visited.
\item We formulate MRB refinement as a search over which positions of the MRB should be exchanged with positions outside it, and solve it offline by MCTS with at most two exchanges. The search prioritizes recovery of the high-order OSD reference codeword and then rewards fewer checked TEPs. We evaluate its observed BLER against conventional OSD under the specified decoding orders and budgets.
\item We train a lightweight online MRB selector to reproduce the exchanges preferred by the offline MCTS, using features derived from the received signal, so that no MCTS search is required at decoding time. The selector performs at most two exchanges and is switched off at signal-to-noise ratios (SNRs) where refinement no longer reduces the overall complexity. \orange{\gray{}}
\item We analyze the decoding complexity of Policy-OSD, including the effect of order reduction and the amortized cost of policy queries, and evaluate it on the $(64,30)$, $(128,30)$, and $(128,64)$ codes. For $k\!=\!30$, MRB refinement reduces the full TEP list from $31{,}931$ (order four) to $466$ (order two) at comparable BLER. For the $(64,30)$ code at $0$~dB, Policy-OSD reduces the average number of checked TEPs from $24{,}256$ for conventional order-4 OSD to $125.83$. Both networks trained on the $(64,30)$ code apply to the $(128,30)$ code without retraining.
\end{itemize}

\gblue{The rest of this paper is organized as follows. Section~\ref{Pre} introduces the preliminaries. Section~\ref{sec:tep_policy} presents the TEP tree, GNN policy, and supervised traversal training. Section~\ref{sec::MCTS} presents offline MCTS and the learned MRB selector. Section~\ref{sec:online_decoding_framework} combines MRB refinement with GNN-guided depth-first search (DFS) for online decoding. Section~\ref{sec:complexity} analyzes the decoding complexity. Section~\ref{sec:results} reports simulation results, and Section~\ref{sec:conclusion} concludes the paper.}

\section{Preliminaries}\label{Pre}
\subsection{Linear Block Codes and Channel Model} \label{sec::model}
A binary linear block code $\mathcal{C}(n,k)$ is defined by a generator matrix $\mathbf{G}\in\{0,1\}^{k\times n}$, assumed to be in systematic form $\mathbf G=[\mathbf I_k\mid\mathbf P]$, 
where $n$ and $k$ denote the length of the codeword and the message, respectively. We index codeword positions by $0,\ldots,n-1$ and information-bit positions by $0,\ldots,k-1$. The codeword $\mathbf{c}$ is obtained as $\mathbf{c}=\mathbf{bG}$, where $\mathbf{b}\in\{0,1\}^k$ is the  binary message. The codeword $\mathbf{c} = [c_0,\ldots,c_{n-1}]$ is transmitted over the additive white Gaussian noise (AWGN) channel with binary phase shift keying (BPSK) modulation. Let {$\mathbf{x}=1-2\mathbf{c} \in\{-1,1\}^n$} be the modulated symbol vector of $\mathbf{c}$ and $\mathbf{w}$ be the AWGN vector with noise power $\sigma^2$, i.e., $w_i \sim \mathcal{N}(0,\sigma^2)$. 
The received signal $\mathbf{r} = [r_0,\ldots,r_{n-1}]$ is obtained as $\mathbf{r=x+\mathbf{w}}$. We define the SNR in decibels as
$\gamma = 10\log_{10}\!\left(\frac{1}{\sigma^2}\right)$.

\subsection{Ordered-Statistics Decoding} 
\label{sec::osd}

OSD achieves near-MLD performance at practical complexity. Let the log-likelihood ratio (LLR) of bit \(i\) be
\[
\lambda_i=\ln\frac{\Pr(c_i=0\mid r_i)}{\Pr(c_i=1\mid r_i)}=\frac{2r_i}{\sigma^2}, \quad i=0,\ldots,n-1.
\]
OSD first permutes the columns of \(\mathbf{G}\) and the components of $\mathbf{r}$ according to descending \(|\lambda_i|\), placing the $k$ most reliable independent positions first. We denote this column permutation as $\pi_{\mathrm{OSD}}$, and write $\mathbf r'=\pi_{\mathrm{OSD}}(\mathbf r)$ for the permuted received vector. Then OSD applies GE to $\pi_{\mathrm{OSD}}(\mathbf{G})$ to obtain the systematic form \gray{}\blue{$\mathbf{G}'=[\mathbf{I}_k\mid\mathbf{P}']$,}
where the first \(k\) positions define the MRB. Since $\pi_{\mathrm{OSD}}$ is determined by the reliabilities $|\lambda_i|$, the systematic matrix $\mathbf G'$ varies from one received block to another, in contrast to the fixed $\mathbf G$. We refer to such quantities as sample-dependent. Let \(\mathbf{b}_0\in\{0,1\}^k\) denote the hard-decision bit vector of the permuted received signal in the MRB. A TEP \(\mathbf{e}\in\{0,1\}^k\) modifies it as \gray{}\blue{$\mathbf{b}_{\mathbf{e}}=\mathbf{b}_0\oplus \mathbf{e}$, and a}
\gray{} candidate codeword is generated by re-encoding $\mathbf{b}_{\mathbf{e}}$\gray{}\blue{, $\mathbf{c}_{\mathbf{e}}'=\mathbf{b}_{\mathbf{e}}\mathbf{G}'$,}
and mapping back to the original bit order\gray{}\blue{, $\mathbf{c}_{\mathbf{e}}=\pi_{\mathrm{OSD}}^{-1}(\mathbf{c}_{\mathbf{e}}')$.}

An order-\(m\) OSD searches only TEPs in $\mathcal E_m=\{\mathbf e\in\{0,1\}^k:w(\mathbf e)\leq m\}$, where $w(\cdot)$ denotes the Hamming weight, typically in ascending  weight since low-weight errors are more likely~\cite{Fossorier1995OSD}. Its complete candidate budget is \gray{}\blue{$M_m=|\mathcal E_m|=\sum_{i=0}^{m}\binom{k}{i}=\mathcal O(k^m)$.}
The actual number of checked TEPs, denoted by $N_{\mathrm{OSD}}\leq M_m$, can be smaller when the stopping criterion terminates the enumeration early. Throughout, we adopt the probability-based OSD (PB-OSD) criterion~\cite[Eqs.~(13) and (14)]{yue2022ordered}, which stops once the estimated probability that the current best candidate is the ML codeword exceeds a threshold $P_{\rm suc}$.
Finally, OSD outputs the candidate minimizing the Euclidean distance to \(\mathbf{r}\)
\[
\hat{\mathbf{c}}=\arg\min_{\mathbf{c}_{\mathbf{e}}}\, d(\mathbf{c}_{\mathbf{e}},\mathbf{r}) = \arg\min_{\mathbf{c}_{\mathbf{e}}}\,\left\|\mathbf{r}-(1-2\mathbf{c}_{\mathbf{e}})\right\|_2,
\]
where $\|\mathbf a\|_2=\bigl(\sum_{i=0}^{n-1}a_i^2\bigr)^{1/2}$ denotes the Euclidean norm of $\mathbf a\in\mathbb R^n$.

\subsection{Monte Carlo Tree Search} 
\label{sec::MCTS::standard}
MCTS is a sampling-based tree-search method that improves decision making by balancing exploration and exploitation. It repeatedly performs four basic stages~\cite{silver2016mastering,silver2017mastering} as follows.

\paragraph{Selection} Starting from the root node, the search follows a tree policy that combines the empirical action value with an exploration bonus to select a child at each visited node.

\paragraph{Expansion} When the search reaches an unexpanded leaf, it adds a valid child. In the MRB-refinement problem, each child corresponds to a legal position exchange.

\paragraph{Evaluation} The newly expanded node is assigned a task-specific value. In this work, the value is \gray{}\blue{the decoder-based reward of Section~\ref{sec:mcts_mrb}, and no} learned value network is used.

\paragraph{Backpropagation} The value is passed back along the visited path, incrementing the visit count and updating the empirical action value of every traversed state--action pair.

\gblue{\gray{}}

\subsection{Graph Neural Network}
\label{sec:pre_gnn}

A GNN operates on graph-structured data through iterative message passing~\cite{gilmer2017neural}. In this work, we use a GNN as the policy for TEP traversal because the systematic generator matrix $\mathbf{G}'=[\mathbf{I}_k\mid\mathbf{P}']$ changes with each received sample and a flattened vector input cannot capture the sample-dependent column structure. We represent $\mathbf{G}'$ as a bipartite graph $\mathcal{G}_{\mathbf{r}}=(\mathcal{V}_I\cup\mathcal{V}_C,\mathcal{E})$, where $\mathcal{V}_I=\{v_{I,i}\}_{i=0}^{k-1}$ and $\mathcal{V}_C=\{v_{C,j}\}_{j=0}^{n-1}$ are the information-bit and code-bit node sets, respectively, and $(v_{I,i},v_{C,j})\in\mathcal{E}$ if and only if $\mathbf{G}'_{i,j}=1$. The GNN follows the standard message-passing form
\begin{align} \label{eq:gnn_generic_message}
\mathbf{m}_v^{(\nu)} \!&=\!
\mathrm{AGG}^{(\nu)}\!\left(\left\{\!\phi^{(\nu)}(\mathbf{h}_u^{(\nu)},\mathbf{h}_v^{(\nu)},\mathbf{f}_{u,v}):u\!\in\!\mathcal{N}(v)\!\right\}\right), \\
\mathbf{h}_v^{(\nu+1)} \!&=\! \rho^{(\nu)}\!\left(\mathbf{h}_v^{(\nu)},\mathbf{m}_v^{(\nu)}\right),
\end{align}
where \(\mathrm{AGG}^{(\nu)}(\cdot)\) is a permutation-invariant aggregation, \(\mathbf{h}_u^{(\nu)}\) and \(\mathbf{h}_v^{(\nu)}\) are the embeddings of nodes \(u\) and \(v\) at layer \(\nu\), respectively,
\(\mathcal{N}(v)\) is the set of neighbors of \(v\), \(\mathbf{f}_{u,v}\) is the edge feature, and \(\phi^{(\nu)},\rho^{(\nu)}\) are learnable functions. On the bipartite graph $\mathcal{G}_{\mathbf{r}}$, $v$ ranges over both information-bit and code-bit nodes, and $\mathcal{N}(v)$ contains only nodes of the opposite type.
\gray{}

\section{\gblue{GNN-Guided TEP Traversal}}
\label{sec:tep_policy}
\gblue{This section first organizes all TEPs within the decoding order into a deterministic tree and derives supervised branch labels from reference target paths. It then presents the GNN policy that operates on the sample-dependent systematic generator matrix $\mathbf{G}'$ and learns the TEP visiting order.}

\subsection{TEP Tree} \label{sec::tree}
{Inspired by \cite{yue2021probability}}, we build a binary tree for TEPs used by the proposed decoder as follows.
\begin{definition}[TEP Tree] \label{def::TEP}
A TEP tree is a deterministic binary tree that enumerates all TEPs $\mathbf{e}\in\{0,1\}^k$ with Hamming weight $w(\mathbf{e})\leq m$, where $1\leq m\leq k$.  Each node corresponds to a TEP $\mathbf{e}$, represented by the strictly increasing index set of its non-zero positions
$$\mathcal{Z}_{\mathbf{e}}=\{z_1,z_2,\ldots,z_\ell\},$$
where $0\le z_1 < z_2 < \cdots < z_\ell<k$ and $\ell=w(\mathbf{e})$. The root of the tree is defined as the all-zero TEP with $\mathcal{Z}_{\mathbf{0}}=\varnothing$. %
From any node $\mathcal{Z}_{\mathbf{e}}$, at most two children are generated:
\begin{itemize}
    \item Extended child 
$
\mathcal{Z}_{\mathbf{e}}^{\mathrm{ext}}=\{z_1,\ldots,z_\ell,\,k-1\}.
$

\item Adjacent child $\mathcal{Z}_{\mathbf{e}}^{\mathrm{adj}}=\{z_1,\ldots,z_{\ell-1},\,z_\ell-1\}.$
\end{itemize}
Children are created only when feasible. The extended child exists when
$\ell\!<\!m$ and either $\ell\!=\!0$ or $z_\ell\!<\!k-1$. The adjacent child exists when
$\ell\!\geq\!1$, $z_\ell\!>\!0$, and either $\ell\!=\!1$ or
$z_\ell\!-\!1\!>\!z_{\ell-1}$.
\end{definition}

\begin{figure}
    \centering
    \includegraphics[width=0.9\linewidth]{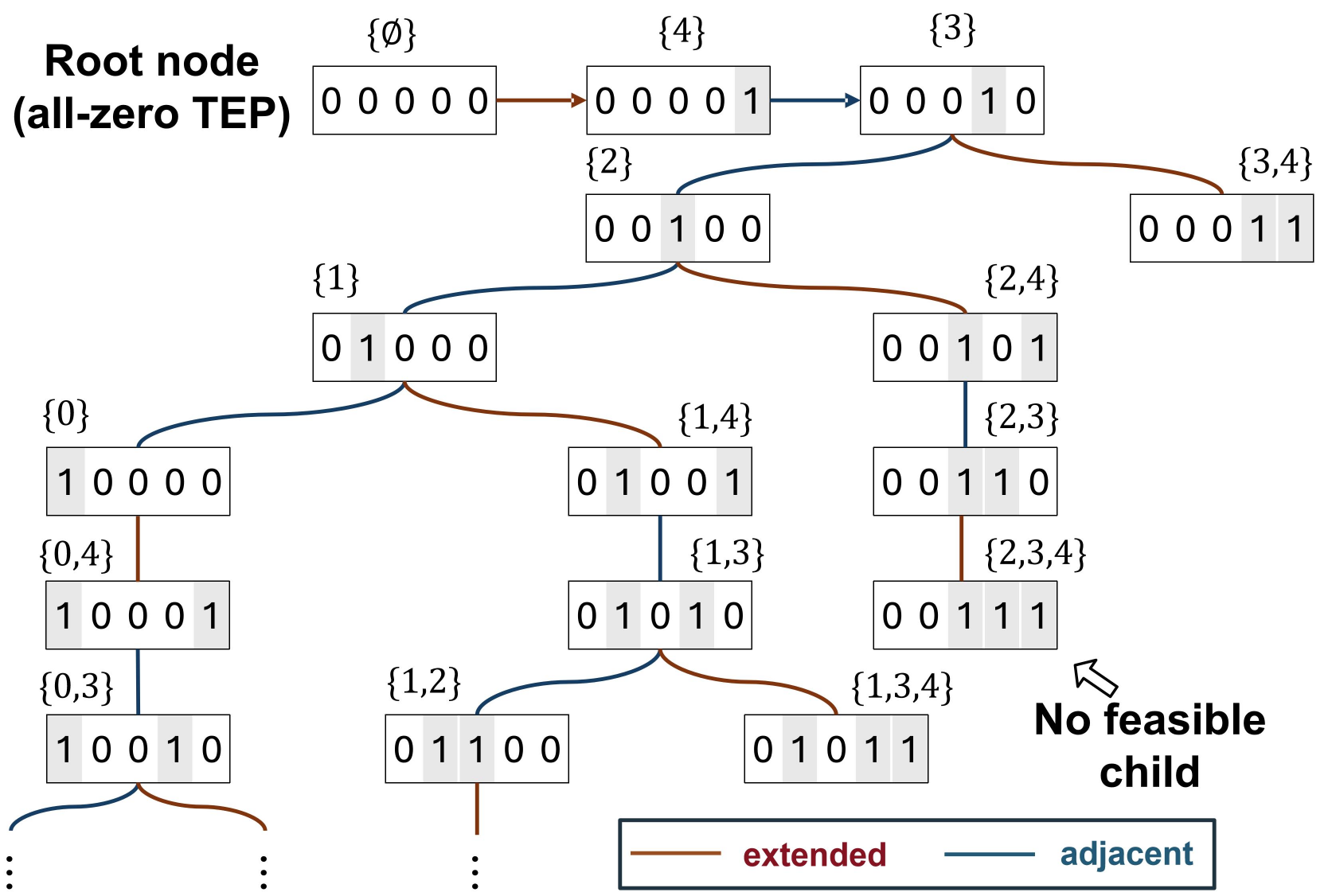}
    \vspace{-0.2cm}
    \caption{{The TEP tree for $k=5$ and $m=3$}.}
    \vspace{-0.2cm}
    \label{fig:tep_tree}
\end{figure}

According to Definition \ref{def::TEP}, a TEP tree is fully determined by $k$ and $m$, and it  enumerates all TEPs with $w({\mathbf{e}})\le m$ exactly once. {Figure~\ref{fig:tep_tree} shows} the TEP tree for $k=5$ and $m=3$. \gray{} The tree contains exactly 26 nodes, enumerating all valid TEPs with $w(\mathbf{e})\leq 3$. Note that from the root node, the weight-3 TEP 00111 is reached in 6 steps, whereas conventional OSD enumerates $\sum_{i=0}^2\binom{5}{i}=16$ TEPs before reaching any weight-3 TEP. %

\begin{remark}[Target TEP]
\label{rem:target_tep}
Let $\tilde{\mathbf c}$ be the reference codeword obtained offline by a sufficiently high-order OSD decoder. For a fixed information basis, the target TEP $\mathbf e^\star$ is the unique TEP that re-encodes to $\tilde{\mathbf c}$. This reference approximates the ML decision; it does not certify that the ML codeword has been found. The target is not derived from the transmitted codeword, which may differ from $\tilde{\mathbf c}$ under noise. It is used only for offline supervision and reference-based analysis.
\end{remark}

Throughout, $t$ indexes the visited tree nodes in the order they are traversed, so that the TEP $\mathbf e_t$ at the $t$-th visited node generates the candidate $\mathbf c'_{\mathbf e_t}=(\mathbf b_0\oplus\mathbf e_t)\mathbf G'$ as in Section~\ref{sec::osd}.

\subsection{\gblue{Supervised TEP Actions}}
\label{sec:supervised_tep_actions}
\gblue{At step $t$, the state $\mathbf s_t=\mathbf e_t$ is the TEP at the current tree node. The complete action set is
\begin{equation}
\mathcal A_{\rm TEP}=\{\texttt{extend},\texttt{adjacent}\},
\label{eq:tep_action_set}
\end{equation}
and the legal-action set $\mathcal M(\mathbf s_t)\subseteq\mathcal A_{\rm TEP}$ contains the feasible operations in Definition~\ref{def::TEP}. An action $a_t\in\mathcal M(\mathbf s_t)$ moves to the corresponding child
\begin{equation}
\mathbf s_{t+1}=f(\mathbf s_t,a_t).
\label{eq:tep_transition}
\end{equation}
For each target TEP $\mathbf e^\star$, we trace its unique path from the root. At every node with two legal actions, referred to as a branching state, the action on this path is stored as the supervised label $a_t^*$. A node with one legal action is traversed directly and requires no label. During inference, the policy chooses which child to visit first at each branching state, and DFS subsequently explores the other child through backtracking. The feasible tree is unchanged for a fixed basis and order, while stopping and budget limits determine which nodes are actually visited. \gray{}}

\subsection{GNN Policy and Graph Design}
\vspace{-0.3em}
\label{sec:policy_gnn}

OSD preprocessing produces the sample-dependent matrix $\mathbf G'$ and the permuted received vector $\mathbf r'$. As discussed in Section~\ref{sec:pre_gnn}, we represent $\mathbf G'$ by the bipartite graph $\mathcal G_{\mathbf r}$ and parameterize the  policy by a GNN over this graph. \blue{Conventional and refined MRBs give different systematic representations of the same code, up to column permutations. The GNN conditions its policy on the current generator graph and state features, allowing direct reuse without retraining.}

The GNN policy is defined as
\begin{equation}
p_{\theta}(\mathbf{s}_t,a_t)=f_{\theta}\!\left(\mathbf{o}(\mathbf r,\mathbf s_t)\right),
\label{eq:gnn_policy}
\end{equation}
where $f_{\theta}$ denotes the composite mapping consisting of graph construction, mean-aggregation message passing, and a readout multilayer perceptron (MLP) with a masked softmax output over the legal-action set $\mathcal{M}(\mathbf{s}_t)$.
Let $\mathbf c'_t\triangleq\mathbf c'_{\mathbf e_t}$ denote the  candidate codeword generated at state $\mathbf s_t$ according to Section~\ref{sec::tree}, and let $\mathbf{x}'_t=1-2\mathbf{c}'_t$ be its BPSK mapping. For the permuted received vector $\mathbf{r}'$, we define the signed-distance vector $\boldsymbol{\delta}_t\in\mathbb R^n$ whose component indexed by $j$ is
\begin{equation}
\delta_{t,j}=(r'_j-x'_{t,j})^2x'_{t,j},\quad j=0,\ldots,n-1.
\label{eq:ge_signed_distance}
\end{equation}
The magnitude $|\delta_{t,j}|=(r'_j-x'_{t,j})^2$ is the per-bit squared Euclidean distance, and $\sum_j|\delta_{t,j}|=d(\mathbf c_{\mathbf e_t},\mathbf r)^2$. For a nonzero residual, the sign of $\delta_{t,j}$ identifies the candidate symbol $x'_{t,j}$; a zero residual carries no such sign information. These are candidate-distance features, which need not retain all channel information. For example, with $x'_{t,j}=1$, both $r'_j=0.5$ and $1.5$ give $\delta_{t,j}=0.25$, although their LLRs differ. The features guide TEP ordering, while candidate metrics and stopping tests use the received vector.

\begin{figure}[t]
    \centering
    \includegraphics[width=0.7\columnwidth]{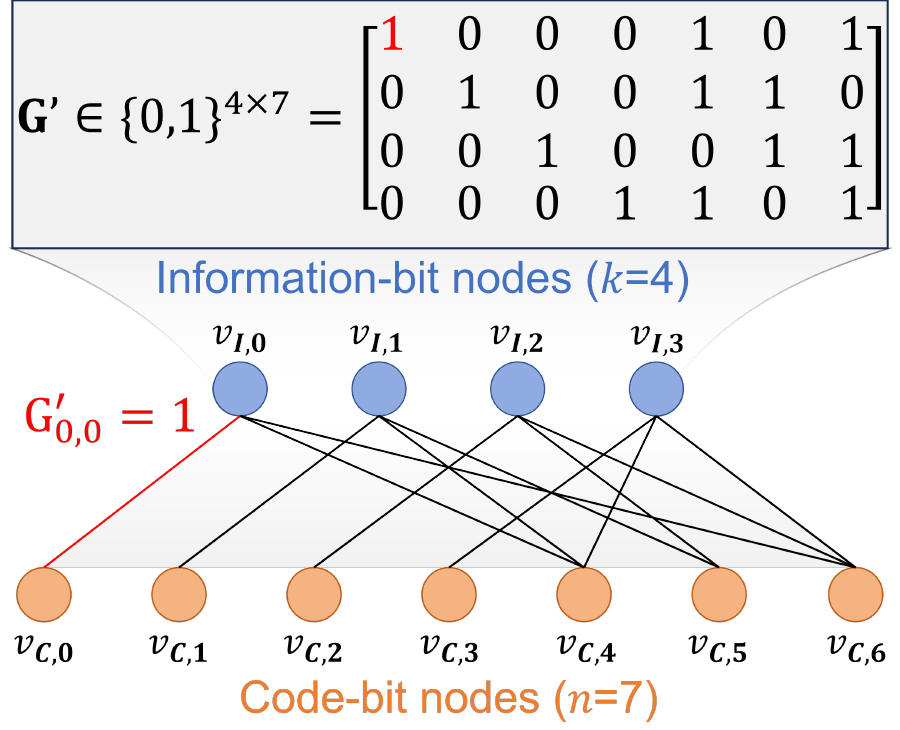}
    \vspace{-0.75em}
    \caption{Bipartite graph representation of the post-GE matrix $\mathbf{G}'$ for OSD, where $(v_{I,i},v_{C,j})\in\mathcal{E}$ if and only if $G'_{i,j}=1$.}
    \vspace{-0.75em}
    \label{fig:bgraph}
\end{figure}

The policy input at state $\mathbf s_t$ consists of
\begin{equation}
\mathbf{o}(\mathbf r,\mathbf s_t)=\big\{\boldsymbol{\delta}_t,\;\mathbf G',\;\mathbf e_t\big\},
\label{eq:ge_raw_obs}
\end{equation}
where $\mathbf G'$ determines the graph topology \blue{in Fig.~\ref{fig:bgraph}}, while $\boldsymbol\delta_t$ and $\mathbf e_t$ determine the node and edge features below.

\gray{}
Before constructing the code-bit node features, the signed-distance components are normalized as
\begin{equation}
\bar{\delta}_{t,j}
=
\frac{\delta_{t,j}}{\alpha_t},
\quad j=0,\ldots,n-1,
\label{eq:gnn_distnorm}
\vspace{-0.5em}
\end{equation}
where 
\begin{equation}
\alpha_t
=
\max\!\left(
\frac{1}{n}\sum_{j=0}^{n-1}|\delta_{t,j}|,\;\varepsilon
\right),
\label{eq:gnn_distnorm_alpha}
\end{equation}
and $\varepsilon>0$ is a small constant preventing division by zero. The scale $\alpha_t$ controls the mean per-bit distance magnitude at state $\mathbf s_t$. Normalization reduces the SNR- and state-dependent scale variation of $\boldsymbol\delta_t$ while preserving the relative candidate-distance magnitudes.

The information-node, code-node, edge, and global features at state $\mathbf s_t$ are
\begin{align}
\mathbf I_{t,i}
&=
\big[\,
[\mathbf e_t]_i,\;
\tfrac{1}{k}\textstyle\sum_{p=0}^{i}[\mathbf e_t]_p
\,\big]\in\mathbb R^2,
\label{eq:info_node_feature}\\
\mathbf V_{t,j}
&=
\big[\,
\bar{\delta}_{t,j},\;
|\bar{\delta}_{t,j}|,\;
c'_{t,j}
\,\big]\in\mathbb R^3,
\label{eq:code_node_feature}\\
\mathbf F_{t,i,j}
&=
\big[\,
1,\;
|\bar{\delta}_{t,j}|
\,\big]\in\mathbb R^2,
\label{eq:edge_feature}\\
\mathbf U_t
&=
\big[\,
\tfrac{1}{n}\textstyle\sum_{j=0}^{n-1}\bar{\delta}_{t,j},\;
\alpha_t,\;
\tfrac{|\mathcal E|}{kn},\;
\tfrac{w(\mathbf e_t)}{k}
\,\big]\in\mathbb R^4.
\label{eq:global_feature}
\end{align}
In \eqref{eq:info_node_feature}, $[\mathbf e_t]_i\in\{0,1\}$ indicates whether position $i$ is flipped by $\mathbf e_t$, 
and the second entry is the normalized cumulative flip count up to position $i$. In \eqref{eq:code_node_feature}, $c'_{t,j}$ is the current candidate bit. In \eqref{eq:edge_feature}, the constant first entry marks edge existence and allows the edge-embedding MLP to learn a distance-independent baseline for every connection, and the second entry carries the incident code-bit distance magnitude. The global feature $\mathbf U_t$ collects the mean signed distance, the distance scale $\alpha_t$ in \eqref{eq:gnn_distnorm_alpha}, the edge density, and the normalized TEP weight.

\begin{figure}[t]
    \centering
    \includegraphics[width=1\columnwidth]{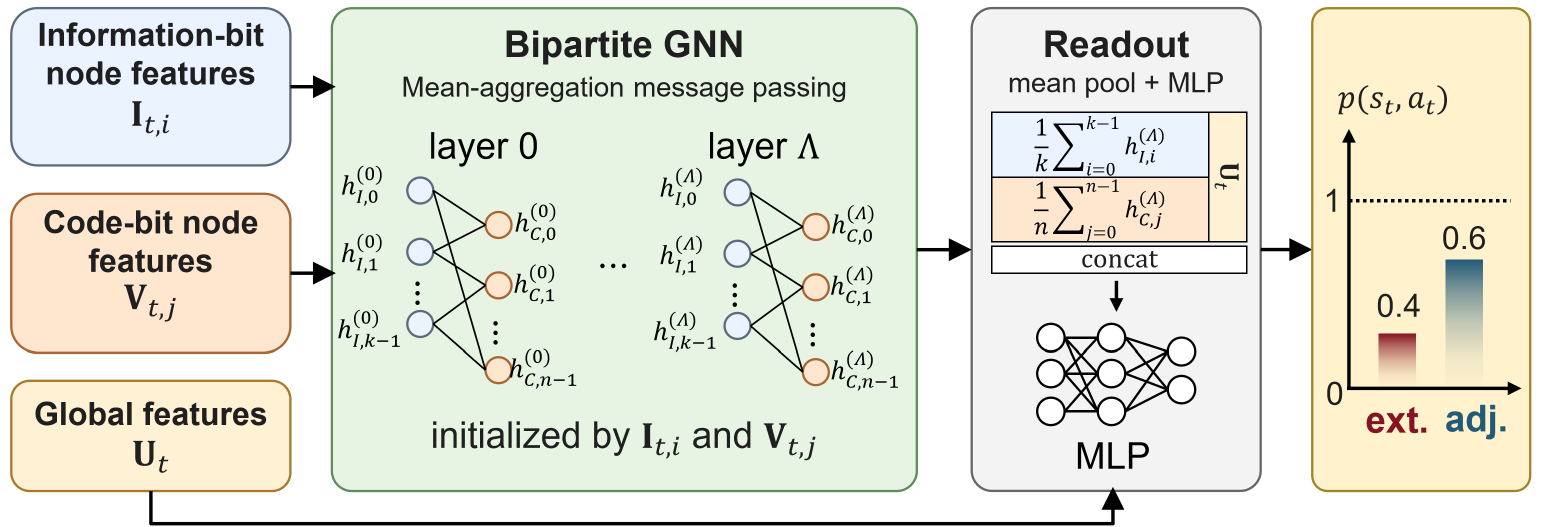}
    \caption{Mean-aggregation message passing on the bipartite graph: information-bit nodes carry TEP features, code-bit nodes carry normalized signed-distance features, and global features are appended at the readout.}
    \vspace{-0.6em}
\label{fig:AGG}
\end{figure}

Let $\mathbf h^{(\nu)}_{I,i}$ and $\mathbf h^{(\nu)}_{C,j}$ denote the embeddings of nodes $v_{I,i}$ and $v_{C,j}$ at layer $\nu$, respectively; for brevity, the state index $t$ is omitted from the embeddings. The initial embeddings are obtained from the raw features through learnable embedding MLPs $\psi_I$, $\psi_C$, and $\psi_E$, i.e.,
\begin{align}
\mathbf h^{(0)}_{I,i}
\!=\!
\psi_I(\mathbf I_{t,i}),
\,\,
\mathbf h^{(0)}_{C,j}
\!=\!
\psi_C(\mathbf V_{t,j}),
\,\,
\mathbf h^{(0)}_{E,i,j}
\!=\!
\psi_E(\mathbf F_{t,i,j}).
\label{eq:gnn_embedding_init}
\end{align}
As illustrated in Fig.~\ref{fig:AGG}, each layer performs mean-aggregation message passing
\begin{align}
\mathbf h^{(\nu+1)}_{C,j}
&\!\!=\!
\rho_C^{(\nu)}\!\!
\left(\!\!
\mathbf h^{(\nu)}_{C,j},
\frac{1}{|\mathcal N(v_{C,j})|}
\!\sum_{i\in\mathcal N(v_{C,j})}
\!\!\!\!\!\!\!\phi_{I\rightarrow C}^{(\nu)}\!\!
\left(
\mathbf h^{(\nu)}_{I,i},
\mathbf h^{(0)}_{E,i,j}
\right)
\!\!\!\right)\!,
\label{eq:gnn_update_code}\\
\mathbf h^{(\nu+1)}_{I,i}
&\!\!=\!
\rho_I^{(\nu)}\!\!
\left(\!\!
\mathbf h^{(\nu)}_{I,i},
\frac{1}{|\mathcal N(v_{I,i})|}
\!\sum_{j\in\mathcal N(v_{I,i})}
\!\!\!\!\!\!\!\phi_{C\rightarrow I}^{(\nu)}\!\!
\left(
\mathbf h^{(\nu)}_{C,j},
\mathbf h^{(0)}_{E,i,j}
\right)
\!\!\!\right)\!,
\label{eq:gnn_update_info}
\end{align}
where \gray{} $\phi_{I\rightarrow C}^{(\nu)}$ and $\phi_{C\rightarrow I}^{(\nu)}$ are message MLPs, and $\rho_C^{(\nu)}$ and $\rho_I^{(\nu)}$ are residual update MLPs. Compared with the general form in \eqref{eq:gnn_generic_message}, the messages here do not include the embedding of the receiving node, which instead enters through $\rho^{(\nu)}$, and the edge embeddings are those of \eqref{eq:gnn_embedding_init}, which are computed once per queried TEP state and reused across the message-passing layers of that policy call. Node degrees are not explicit features but enter implicitly through the mean-aggregation denominators.
After $\Lambda$ message-passing layers, the graph-level representation is
\begin{equation}
\mathbf h_{\mathcal G,t}
=
\left[
\frac{1}{k}\sum_{i=0}^{k-1}\mathbf h^{(\Lambda)}_{I,i},\;
\frac{1}{n}\sum_{j=0}^{n-1}\mathbf h^{(\Lambda)}_{C,j},\;
\mathbf U_t
\right],
\label{eq:gnn_readout}
\end{equation}
and a readout MLP maps $\mathbf{h}_{\mathcal{G},t}$ to the masked action distribution $p_{\theta}(\mathbf{s}_t,a_t)$ in \eqref{eq:gnn_policy}.

\subsection{\gblue{Policy Training from Target TEP Paths}}
\label{sec:policy_training}
\gblue{Since every target TEP has a unique root-to-target path, its branch actions are directly available as labels, and no search is required during training. Let $\tilde{\mathbf c}_i$ denote the reference codeword of $\mathbf r_i$ in Remark~\ref{rem:target_tep}, and let $\pi_{\mathrm{OSD},i}$ and $\mathbf b_{0,i}$ be the permutation and the MRB hard decision produced by conventional OSD preprocessing. The target TEP is
\begin{equation}
\mathbf e_i^\star=[\pi_{\mathrm{OSD},i}(\tilde{\mathbf c}_i)]_{0:k-1}\oplus\mathbf b_{0,i},
\label{eq:train_target_tep}
\end{equation}
where $[\cdot]_{0:k-1}$ denotes the first $k$ components. The training set is
\begin{equation}
\mathcal D_{\mathrm{train}}=\{(\mathbf r_i,\mathbf e_i^\star)\}_{i=1}^{N_{\rm tr}}.
\label{eq:train_data}
\end{equation}
Each retained received vector $\mathbf r_i$ is paired
with a single target TEP $\mathbf e_i^\star$, whose path
provides the labeled branching states.
We generate $10{,}000$ independent AWGN received vectors \blue{of uniformly random codewords} per training SNR point on a $1$-dB grid.
After conventional OSD preprocessing (reliability sorting and GE), we compute the target TEP using \eqref{eq:train_target_tep} and retain samples satisfying $w(\mathbf e_i^\star)\le m$, so the retained sample count varies with SNR.
The targets are defined on the conventional MRB, and the GNN policy is trained independently of the MRB selector in Section~\ref{sec::MCTS}.

\gray{} Let $\mathcal B$ be a mini-batch of  labeled branching states. The GNN parameters $\theta$ are trained by
\begin{equation}
\mathcal L_{\mathrm{pol}}(\theta)=-\frac{1}{|\mathcal B|}\sum_{(\mathbf s_t,a_t^*)\in\mathcal B}\log p_{\theta}(\mathbf s_t,a_t^*).
\label{eq:policy_loss}
\end{equation}
The training procedure is summarized in Algorithm~\ref{alg:supervised_train}.

\begin{algorithm}[t]
\small
\caption{GNN Policy Training from Target TEP Paths}
\label{alg:supervised_train}
\DontPrintSemicolon
\SetInd{0.2em}{0.6em}
\SetAlgoVlined
\SetKwInput{KwInput}{Input}
\SetKwInput{KwOutput}{Output}
\KwInput{Training set $\mathcal D_{\mathrm{train}}$, batch size $|\mathcal B|$, decoding order $m$}
\KwOutput{Trained GNN policy $f_\theta$}
Initialize training buffer $\mathcal B\leftarrow\emptyset$.\;
\ForEach{$(\mathbf r_i,\mathbf e_i^\star)\in\mathcal D_{\mathrm{train}}$}{
Apply conventional OSD preprocessing.\;
Trace the unique root-to-$\mathbf e_i^\star$ path in the TEP tree.\;
\gblue{At each branching state $\mathbf s_t$, store
$(\mathbf s_t,a_t^*)$ in $\mathcal B$, where $a_t^*$
is the action along the target path.}\;
\If{the batch is full}{Update $\theta$ by minimizing \eqref{eq:policy_loss}; reset $\mathcal B$.\;}
}
\end{algorithm}
}

\section{\gblue{MCTS-Guided MRB Refinement}}
\label{sec::MCTS}
{\color[rgb]{0,0,0}
We refine the conventional MRB through a sequence of  exchanges, each replacing one MRB position by a position outside the MRB such that the $k$ selected columns of $\mathbf G$ remain linearly independent, to reduce the number of TEPs checked by OSD without degrading the BLER. MCTS evaluates these exchange paths offline, and its visit distributions supervise the MRB selector used at the receiver.

\subsection{MRB-Refinement Search Formulation}
\label{sec:mrb_mcts_elements}
Let $H\in\mathbb N$ denote the maximum number of position exchanges along an MRB-refinement path, and let $q=0,\ldots,H$ denote the number of completed exchanges. The search is specified as follows.

\begin{itemize}
\item \textbf{State}: let $B_q$ be a set of $k$ code-position indices whose corresponding columns in $\mathbf G$ are linearly independent. The search state is
\begin{equation}
s_q^{\rm M}=(B_q,q,B_{q-1}),\qquad B_{-1}=\emptyset,
\label{eq:mrb_state}
\end{equation}
where $B_0$ is the conventional MRB and $B_{q-1}$ records the parent basis. The superscript ${\rm M}$ distinguishes MRB refinement from TEP traversal. \gray{} Let $(b_{q,0},\ldots,b_{q,k-1})$ list the positions of $B_q$ in descending order of $|\lambda_i|$, and let $\pi_q$ be the column permutation that places these positions first, so that $\pi_0$ coincides with $\pi_{\mathrm{OSD}}$ on the first $k$ positions. GE on $\pi_q(\mathbf G)$ gives the systematic matrix $\mathbf G'_q=[\mathbf I_k\mid\mathbf P'_q]$. We refer to the column of $\mathbf G'_q$ that originates from code position $v$ as column $v$, so that $[\mathbf G'_q]_{j,v}$ is well defined, and row $j$ of $\mathbf G'_q$ has a one in column $b_{q,j}$ and zeros in the other columns of $B_q$.

\item \textbf{Action}: for $q<H$, the complete action set is
\begin{equation}
\mathcal A_{\rm M}(s_q^{\rm M})
={}\{\texttt{STOP}\}
\cup\{(u,v):u\in B_q,\ v\notin B_q\},
\label{eq:mrb_action_set}
\end{equation}
where $u$ and $v$ are the outgoing and incoming positions, respectively. An exchange $a=(u,v)$ replaces $u$ by $v$, giving
\begin{equation}
B_{q+1}=(B_q\setminus\{u\})\cup\{v\}.
\label{eq:mrb_exchange}
\end{equation}
An exchange is legal only if the columns of $\mathbf G$ indexed by $B_{q+1}$ remain linearly independent, since GE cannot otherwise bring $\pi_{q+1}(\mathbf G)$ into systematic form. An exchange $(b_{q,j},v)$ keeps the $k$ selected columns linearly independent if and only if $[\mathbf G'_q]_{j,v}=1$. The legal-action set $\mathcal M_{\rm M}(s_q^{\rm M})$ therefore consists of \texttt{STOP} and these exchanges, excluding an immediate return to the parent basis, i.e., $B_{q+1}\neq B_{q-1}$.
Selecting \texttt{STOP} retains the current MRB and terminates refinement, as does reaching depth $H$. We use $H=2$ throughout.

\item \textbf{Reward} $R_{\rm M}(B)$: a decoder-level measure of the quality of $B$ relative to $B_0$, which prioritizes recovery of the reference codeword $\tilde{\mathbf c}$ of Remark~\ref{rem:target_tep} and then rewards a reduction in the number of checked TEPs, as defined in \eqref{eq:mrb_decoder_reward}.

\item \textbf{Action value} $Q(s,a)$: the empirical mean of the rewards obtained by simulations taking action $a$ from state $s$. 
\end{itemize}

\subsection{Offline MCTS for MRB Refinement}
\label{sec:mcts_mrb}
For each offline sample $\mathbf r$ with reference codeword $\tilde{\mathbf c}$, conventional OSD preprocessing gives the root state $s_0^{\rm M}$ with basis $B_0$.  The MRB selector $p_{\theta_{\rm M}}^{\rm M}(a\mid s)$, described in Section~\ref{sec:mrb_selector_design}, is held fixed during search and serves as the prior of the search.

Each simulation selects actions by the PUCT score~\cite{silver2017mastering}
\begin{equation}
\mathrm{PUCT}(s,a)
={}Q(s,a)
+c_{\rm puct}\,p_{\theta_{\rm M}}^{\rm M}(a\mid s)
\frac{\sqrt{N(s)}}{1+N(s,a)},
\label{eq:mrb_puct}
\end{equation}
where $N(s)$ and $N(s,a)$ are the state and action visit counts, and $c_{\rm puct}>0$ controls exploration. \gray{} The conventional MRB $B_0$ is first decoded by order-$m$ OSD, since the reward of every other basis is measured relative to it. Then MCTS runs $K_{\rm MRB}$ simulations, each following four stages.

\paragraph{Selection}
A simulation descends from the root by selecting, at each state, the legal action with the largest PUCT score. On the first visit to a state, \texttt{STOP} is selected, so that a basis is scored before any of its exchanges. Selection ends when an unexpanded exchange is selected, \texttt{STOP} is selected, or depth $H$ is reached.

\paragraph{Expansion}
The new basis of an unexpanded exchange is obtained by \eqref{eq:mrb_exchange} and added as a child, with its visit counts and action values initialized to zero. 

\paragraph{Evaluation}
The basis $B$ at which selection ended is decoded by order-$m$ OSD with the stopping criterion of Section~\ref{sec::osd}. Let $C_m(B)$ be the number of checked TEPs, and let $\chi_m(B)$ equal one if the decoder recovers $\tilde{\mathbf c}$ and zero otherwise. Relative to $B_0$, the reward is
\begin{equation}
\begin{aligned}
R_{\rm M}(B)
={}&\frac34\bigl[\chi_m(B)-\chi_m(B_0)\bigr]\\
&+\frac14\orange{\chi_m(B)}\tanh\!\left(\log\frac{C_m(B_0)+1}{C_m(B)+1}\right).
\end{aligned}
\label{eq:mrb_decoder_reward}
\end{equation}
\orange{The cost term vanishes for failed bases, whose reward is zero if the original basis also fails and $-3/4$ otherwise. \gray{}\blue{Blocks on which neither $B_0$ nor any explored basis succeeds give zero reward to every action and are retained without downweighting, so their visit targets are determined by the search prior and exploration.}}

\paragraph{Backpropagation}
The reward is propagated back along the simulated path, incrementing the visit count of each traversed state and action and updating $Q(s,a)$  as the running mean of the rewards received. Thus the value of an exchange includes the rewards of subsequent exchanges explored through it.

After $K_{\rm MRB}$ simulations, the output of the search is the path that follows the largest action visit count at each state, from the root until \texttt{STOP} or depth $H$. Its nonterminal states and their action visit counts are retained to train the selector, as described in Section~\ref{sec:mrb_selector_training}.

\subsection{MRB Selector Architecture}
\label{sec:mrb_selector_design}
The selector, with trainable parameters $\theta_{\rm M}$, maps a state $s_q^{\rm M}$ to a distribution $p_{\theta_{\rm M}}^{\rm M}(a\mid s_q^{\rm M})$ over $\mathcal M_{\rm M}(s_q^{\rm M})$, using quantities available at the receiver. Its inputs are a vector $\mathbf x^{\rm p}_{q,j}\in\mathbb R^{6}$ of features of each basis position $b_{q,j}$ and a vector $\mathbf x^{\rm a}_{q,a}\in\mathbb R^{18}$ of features of each legal exchange $a$, summarized in Table~\ref{tab:selector_features}. These describe channel reliability, the code structure, and the changes induced by an exchange. \gray{}

In the table, $B=B_q$ is the current basis and $B'=(B\setminus\{u\})\cup\{v\}$ is the basis after the exchange $a=(u,v)$, with $u=b_{q,j}$ and $j\in\{0,\ldots,k-1\}$. We write $\mathbf G'_B$ and $\pi_B$ for the systematic matrix and permutation of any basis $B$. The vector $\boldsymbol\beta_a=[\mathbf G'_q]_{:,v}$ represents the entering column in the current basis, and $[\boldsymbol\beta_a]_j=1$ for every legal exchange. Row $j$ of $\mathbf G'_q$ is the change of the re-encoded codeword when bit $b_{q,j}$ alone is flipped, so $w([\mathbf G'_q]_{j,:})/n$ is the fraction of codeword bits it toggles, and $w(\boldsymbol\beta_a)/k$ is the fraction of basis columns that represent the entering column.

The observation, channel-error-probability, rank-and-margin, and basis-reliability features use the following quantities. Received amplitudes are scaled by $\bar r\!=\!\max\{n^{-1}\!\sum_{i=0}^{n-1}\!|r_i|,10^{-6}\}$. The quantities $\mu_B\!=\!k^{-1}\!\sum_{i\in B}\!|r_i|$ and $r^{\min}_B\!=\!\min_{i\in B}\!|r_i|$ are the mean and minimum amplitudes in $B$. The normalized rank $\eta_i\in[0,1]$ of position $i$ equals $0$ for the largest $|r_i|$ and $1$ for the smallest, with uniform spacing $1/(n-1)$ in between. The channel hard-decision error probability is $p_i=(1+e^{|\lambda_i|})^{-1}$.

The metric-change feature of Table~\ref{tab:selector_features} compares the zero-TEP candidates of $B$ and $B'$. The candidate of a basis $B$ is its zero-TEP re-encoding, 
\begin{equation}
\mathbf c_0(B)=\pi_B^{-1}(\mathbf b_{0,B}\mathbf G'_B),
\label{eq:mrb_input_metric1}
\end{equation}
whose squared distance to $\mathbf r$ is
\begin{equation}
D_B=d(\mathbf c_0(B),\mathbf r)^2,
\label{eq:mrb_input_metric2}
\end{equation}
where $\mathbf b_{0,B}$ is the hard-decision vector $\mathbf b_0$ of Section~\ref{sec::osd} for the basis $B$. The feature is the relative decrease of $D_B$ after the exchange, positive when the candidate moves closer to $\mathbf r$, with $\epsilon_D=10^{-9}$ preventing division by zero.

The column-structure features are the normalized Hamming weights of the columns $\mathbf g_u$ and $\mathbf g_v$ of $\mathbf G$, of their \orange{componentwise sum over $\mathrm{GF}(2)$}, $\mathbf g_u\oplus\mathbf g_v$, and of their componentwise product $\mathbf g_u\wedge\mathbf g_v$. The last group carries the SNR $\gamma$ and the number $q$ of completed exchanges. Components follow the table order, with endpoint $u$ before $v$.

\begin{table}[t]
\centering
\caption{MRB-selector features, with six per basis position and 18 per legal exchange.}
\label{tab:selector_features}
\footnotesize
\setlength{\tabcolsep}{2pt}
\begin{tabularx}{\columnwidth}{|>{\raggedright\arraybackslash}p{0.32\columnwidth}|>{\raggedright\arraybackslash}X|c|}
\hline
\textbf{Group} & \textbf{Scalar components} & \textbf{Dim.}\\ \hline
\multicolumn{3}{|l|}{Position $b_{q,j}\in B$: $\mathbf x^{\rm p}_{q,j}\in\mathbb R^6$}\\ \hline
Observation & $r_{b_{q,j}}/\bar r$, $|r_{b_{q,j}}|/\bar r$ & 2\\ \hline
Channel error prob. & $p_{b_{q,j}}$ & 1\\ \hline
Rank and margin & $\eta_{b_{q,j}}$, $(|r_{b_{q,j}}|-r^{\min}_B)/\bar r$ & 2\\ \hline
Row density & $w([\mathbf G'_q]_{j,:})/n$ & 1\\ \hline
\multicolumn{3}{|l|}{Exchange $a=(u,v)$: $\mathbf x^{\rm a}_{q,a}\in\mathbb R^{18}$}\\ \hline
Metric change & $(D_B-D_{B'})/(D_B+\epsilon_D)$ & 1\\ \hline
Basis reliability & $(\mu_{B'}-\mu_B)/\bar r$, $(r^{\min}_{B'}-r^{\min}_B)/\bar r$ & 2\\ \hline
Endpoints & $r_i/\bar r$, $|r_i|/\bar r$, $\eta_i$, for $i=u,v$ & 6\\ \hline
Endpoint differences & $(|r_v|-|r_u|)/\bar r$, $\eta_v-\eta_u$ & 2\\ \hline
Column structure & $w(\mathbf g_u)/k$, $w(\mathbf g_v)/k$, $w(\mathbf g_u\oplus\mathbf g_v)/k$, $w(\mathbf g_u\wedge\mathbf g_v)/k$, $w(\boldsymbol\beta_a)/k$ & 5\\ \hline
SNR and step & $\gamma/10$, $q$ & 2\\ \hline
\end{tabularx}
\end{table}

Before encoding, each scalar feature is standardized using its training-set mean and standard deviation\gray{}.

The selector embeds the position and exchange features by two MLPs $\psi_{\rm p}$ and $\psi_{\rm a}$, shared across positions and across exchanges, respectively, and pools the position embeddings as follows:
\begin{equation}
\begin{aligned}
\mathbf h^{\rm p}_{q,j}&=\psi_{\rm p}(\mathbf x^{\rm p}_{q,j}),\qquad
\mathbf h^{\rm a}_{q,a}=\psi_{\rm a}(\mathbf x^{\rm a}_{q,a}),\\
\mathbf h^{\rm s}_{q}&=\Bigl[\tfrac1k\textstyle\sum_{j=0}^{k-1}\mathbf h^{\rm p}_{q,j},\;\max_{0\le j<k}\mathbf h^{\rm p}_{q,j}\Bigr],\\
\bar{\mathbf h}^{\rm p}_{q,a}&=\tfrac{1}{w(\boldsymbol\beta_a)}\textstyle\sum_{j':[\boldsymbol\beta_a]_{j'}=1}\mathbf h^{\rm p}_{q,j'},
\end{aligned}
\label{eq:sel_embed}
\end{equation}
Here, the superscripts ${\rm p}$, ${\rm a}$, and ${\rm s}$ label position, exchange, and state embeddings, respectively; $[\cdot,\cdot]$ denotes concatenation, and the maximum is taken component-wise.
The index $j'$ runs over all basis positions with $[\boldsymbol\beta_a]_{j'}=1$, so $\bar{\mathbf h}^{\rm p}_{q,a}$ is their mean embedding.
For an exchange $a=(b_{q,j},v)$, $j$ denotes the outgoing basis position, which belongs to this set for every legal exchange.
An MLP $\phi_{\rm a}$ produces the exchange score from its own embedding, this mean embedding, the outgoing-position embedding, and the state embedding,
\begin{equation}
\xi_{q,a}=\phi_{\rm a}\bigl(\bigl[\mathbf h^{\rm a}_{q,a},\;\bar{\mathbf h}^{\rm p}_{q,a},\;\mathbf h^{\rm p}_{q,j},\;\mathbf h^{\rm s}_q\bigr]\bigr),
\label{eq:sel_exchange_score}
\end{equation}
and the score of \texttt{STOP} is $\xi_{q,\texttt{STOP}}=\phi_{\rm s}(\mathbf h^{\rm s}_q)$, with a second MLP $\phi_{\rm s}$. The selector output is the softmax over the legal-action set,
\begin{equation}
p_{\theta_{\rm M}}^{\rm M}(a\mid s_q^{\rm M})=\frac{\exp(\xi_{q,a})}{\sum_{a'\in\mathcal M_{\rm M}(s_q^{\rm M})}\exp(\xi_{q,a'})}.
\label{eq:sel_policy}
\end{equation}
\orange{The position and exchange encoders have widths $6\!\to\!32\!\to\!32$ and $18\!\to\!128\!\to\!128$, respectively\gray{}\blue{, and} the exchange and \texttt{STOP} readouts have widths $256\!\to\!128\!\to\!1$ and $64\!\to\!64\!\to\!1$. All linear layers include biases, and each hidden layer uses \blue{the Gaussian error linear unit (}GELU\blue{) activation}.}

\subsection{MRB Selector Training}
\label{sec:mrb_selector_training}
The selector is trained in $L_{\rm M}$ rounds, starting from random initialization. Each round runs the offline search of Section~\ref{sec:mcts_mrb} with the current selector as prior and then updates $\theta_{\rm M}$ on the search results. At each retained state $s$, the visit counts define the target distribution
\begin{equation}
\omega(a\mid s)
=\frac{N(s,a)^{1/\tau_v}}
{\sum_{a'\in\mathcal M_{\rm M}(s)}N(s,a')^{1/\tau_v}},
\label{eq:mrb_visit_target}
\end{equation}
where $\tau_v\in(0,1]$ is a temperature, and $\tau_v<1$ sharpens the distribution toward the most visited actions. 

The  pairs $(s,\omega(\cdot\mid s))$ collected in a round form the set $\mathcal D_{\rm M}$, which is split into a training and a validation partition such that all states of the same offline sample fall in the same partition. The selector parameters $\theta_{\rm M}$ are then trained on mini-batches $\mathcal B_{\rm M}$ from the training partition by minimizing the cross-entropy
\begin{equation}
\begin{aligned}
\mathcal L_{\rm visit}(\theta_{\rm M})
=-\frac1{|\mathcal B_{\rm M}|}
\sum_{(s,\omega)\in\mathcal B_{\rm M}}
\sum_{a\in\mathcal M_{\rm M}(s)}
&\omega(a\mid s)\\[-0.2em]
&{}\cdot\log p_{\theta_{\rm M}}^{\rm M}(a\mid s).
\end{aligned}
\label{eq:mrb_selector_loss}
\end{equation}
The parameters with the smallest loss on the validation partition are kept. 

The updated selector supplies the PUCT prior in the next round, whose search produces a new set $\mathcal D_{\rm M}$ that replaces the previous one.  Algorithm~\ref{alg:mrb_mcts} summarizes the procedure, and the training settings are given in Section~\ref{sec:results}.

\begin{algorithm}[t]
\small
\caption{MRB Selector Training by Offline MCTS}
\label{alg:mrb_mcts}
\DontPrintSemicolon
\SetInd{0.2em}{0.6em}
\SetAlgoVlined
\SetKwInput{KwInput}{Input}
\SetKwInput{KwOutput}{Output}
\KwInput{Offline samples $(\mathbf r_i,\tilde{\mathbf c}_i)$, randomly initialized selector $\theta_{\rm M}^{(0)}$, rounds $L_{\rm M}$, simulations $K_{\rm MRB}$, depth $H$, order $m$, exploration constant $c_{\rm puct}$, temperature $\tau_v$}
\KwOutput{Trained selector $p_{\theta_{\rm M}^{(L_{\rm M})}}^{\rm M}$}
\For{$\kappa=0,\ldots,L_{\rm M}-1$}{
    Use $p_{\theta_{\rm M}^{(\kappa)}}^{\rm M}$ as the search prior and initialize $\mathcal D_{\rm M}\leftarrow\emptyset$\;
    \ForEach{offline sample}{
        Construct $B_0$, initialize the search tree, and decode on $B_0$\;
        Run $K_{\rm MRB}$ simulations using Selection, Expansion, Evaluation, and Backpropagation\;
        Follow the largest visit counts from the root until \texttt{STOP} or depth $H$, and store $(s,\omega(\cdot\mid s))$ of \eqref{eq:mrb_visit_target} for each nonterminal state $s$ on this path in $\mathcal D_{\rm M}$\;
    }
    Split $\mathcal D_{\rm M}$ into a training and a validation partition by offline sample\;
    Update $\theta_{\rm M}$ on the training partition of $\mathcal D_{\rm M}$ using \eqref{eq:mrb_selector_loss}\;
    Set $\theta_{\rm M}^{(\kappa+1)}$ to the parameters with the smallest validation loss\;
}
\Return $p_{\theta_{\rm M}^{(L_{\rm M})}}^{\rm M}$\;
\end{algorithm}
}

\section{\gblue{Online Policy-Guided OSD}}
\label{sec:online_decoding_framework}
\gblue{Online decoding first applies the MRB selector to refine the MRB, then performs GNN-guided depth-first TEP search over the refined MRB.}

\subsection{\gblue{Online MRB Refinement}}
\label{sec:online_mrb}
{\color[rgb]{0,0,0}
Conventional OSD preprocessing gives the initial basis $B_0$. At each refinement step $q$, the receiver computes the features in Table~\ref{tab:selector_features} and selects
\begin{equation}
a_q^{\rm M}=\arg\max_{a\in\mathcal M_{\rm M}(s_q^{\rm M})}
p_{\theta_{\rm M}}^{\rm M}(a\mid s_q^{\rm M}).
\label{eq:online_mrb_selection}
\end{equation}
 An exchange updates the basis by \eqref{eq:mrb_exchange} and $\mathbf G'_{q+1}$ by GE, while \texttt{STOP} retains the current basis and ends refinement. The procedure continues until \texttt{STOP} is selected or $H$ exchanges have been performed, and the final $\mathbf G'_q$ replaces $\mathbf G'$ in the TEP search of Section~\ref{sec:online_decoding}.

\textcolor[rgb]{0,0,0}{For the latency-oriented implementation, let $\Gamma_{\rm M}$ denote the SNR interval in which MRB refinement is activated. This interval is chosen so that the average time saved in TEP search exceeds the additional cost of selector feature construction, inference, and basis updates.
The intervals are fixed at $[0,2.5]$~dB for $(64,30)$ and $(128,64)$, and $[-2,-0.5]$~dB for $(128,30)$, including the endpoints.
At higher SNR outside these intervals, early stopping leaves too little search-time savings to offset this overhead, so the selector is bypassed and the GNN policy decodes $B_0$ at the conventional OSD order.}
}

\subsection{Policy-Guided DFS Online Decoding}
\vspace{-0.2em}
\label{sec:online_decoding}

The GNN policy of Section~\ref{sec:tep_policy} then guides a DFS of the TEP tree built on the refined MRB. For each visited state $\mathbf s_t$ with TEP $\mathbf e_t$, let $\mathbf c_{\mathbf e_t}$ denote the codeword candidate generated from the refined MRB as in Section~\ref{sec::tree}. The OSD decoder evaluates the Euclidean distance \gray{}\blue{$d_t=d(\mathbf c_{\mathbf e_t},\mathbf r)$}
and updates the best candidate \gray{}\blue{by $(\hat{\mathbf c},d_{\min})\leftarrow(\mathbf c_{\mathbf e_t},d_t)$ if $d_t<d_{\min}$,}
initialized with $d_{\min}=\infty$.
\blue{The policy changes only the TEP visiting order and can be combined with any existing early-stopping or TEP-pruning technique. We use the PB-OSD criterion described in Section~\ref{sec::osd}, whose candidate-wise statistic is independent of the visiting order.}

\begin{figure}[t]
    \centering
    \includegraphics[width=0.9\linewidth]{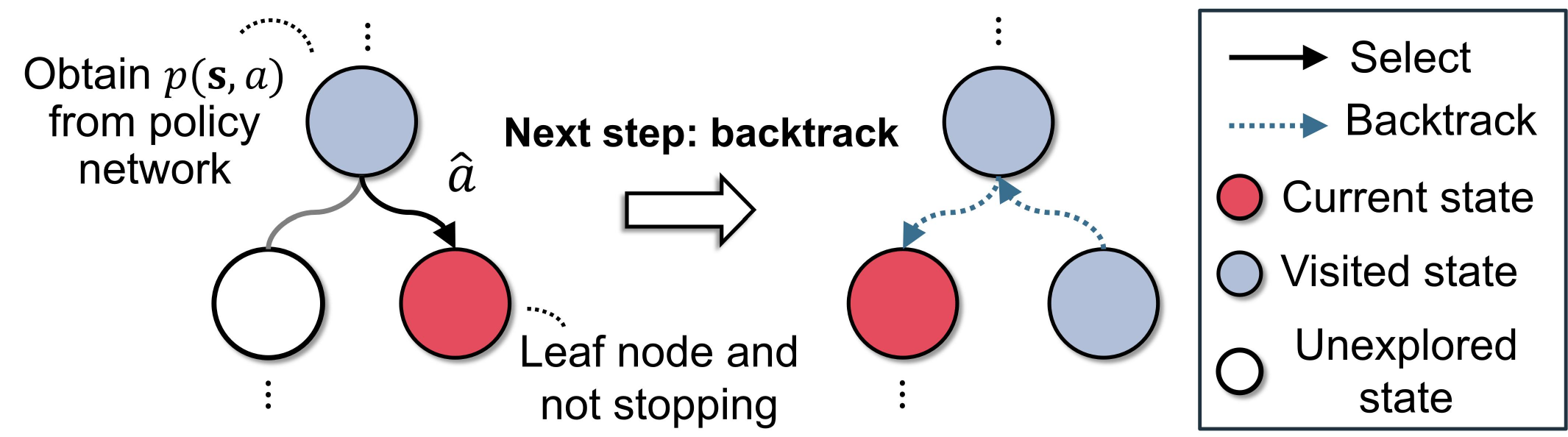}
    \vspace{-0.70em}
    \caption{Example of depth-first TEP search. The search first visits the right child via the preferred action $\hat a$, then backtracks to explore the left child.}
    \label{fig:DFS}
\end{figure}

At  a branching state $\mathbf s_t$, where both children of Definition~\ref{def::TEP} exist and hence $|\mathcal M(\mathbf s_t)|=2$, the trained policy is queried to select
\begin{equation}
\hat a_t
=
\arg\max_{a_t\in\mathcal M(\mathbf s_t)}
p_{\theta}(\mathbf s_t,a_t).
\label{eq:dfs_policy_action}
\end{equation}
The lower-priority child is pushed onto the LIFO stack first and the policy-preferred child second, so the preferred child is visited next and the alternative remains available for backtracking\blue{, as illustrated in Fig.~\ref{fig:DFS}}. A state with one legal action is expanded without a policy query.

\textcolor[rgb]{0,0,0}{An ideal traversal along the root-to-target path checks at most $1+m(2k-m+1)/2$ TEPs, including the root. We use a larger budget $M=\min\{3{,}000,M_m\}$ to allow backtracking after incorrect policy actions. The decoder checks $N_{\mathrm{prop}}\leq M$ TEPs and returns the minimum-distance candidate found when the PB-OSD criterion is met, the search space is exhausted, or the budget is reached.} The decoder output is \gray{}\blue{$\hat{\mathbf c}=\mathrm{Dec}(\mathbf r;M)$,}
as summarized in Algorithm~\ref{alg:policy_infer}.

\begin{algorithm}[t]
\small
\caption{Online Decoding of Policy-OSD}
\label{alg:policy_infer}
\DontPrintSemicolon
\SetInd{0.2em}{0.6em}
\SetAlgoVlined
\SetKwInput{KwInput}{Input}
\SetKwInput{KwOutput}{Output}

\KwInput{Received vector $\mathbf r$, SNR $\gamma$, decoding order $m$, trained GNN policy $f_\theta$, trained MRB selector $p_{\theta_{\rm M}}^{\rm M}$, checked-TEP cap $M$, refinement depth $H$, activation interval $\Gamma_{\rm M}$, stopping threshold $P_{\rm suc}$}
\KwOutput{Decoded codeword $\hat{\mathbf c}=\mathrm{Dec}(\mathbf r;M)$}

\gblue{If $\gamma\in\Gamma_{\rm M}$, refine the conventional MRB using \eqref{eq:online_mrb_selection} until \texttt{STOP} or $H$ exchanges, and take $\mathbf G'$ and $\mathbf b_0$ from the refined MRB.}\;

Initialize $\mathbf s_0=\mathbf 0$, $d_{\min}\leftarrow\infty$, and the LIFO stack $\mathcal S_{\rm DFS}\leftarrow[\mathbf s_0]$.\;

\For{$t=0,\ldots,M-1$}{
    \If{$\mathcal S_{\rm DFS}=\emptyset$}{
        \Return $\hat{\mathbf c}$.\tcp*{search space exhausted}
    }
    Pop the top state $\mathbf s_t$ from $\mathcal S_{\rm DFS}$ and set $\mathbf e_t=\mathbf s_t$.\;
    Generate $\mathbf c_{\mathbf e_t}$ according to Section~\ref{sec::tree} and compute $d_t$\gray{}.\;
    \gray{}\blue{If $d_t<d_{\min}$, set $(\hat{\mathbf c},d_{\min})\leftarrow(\mathbf c_{\mathbf e_t},d_t)$.}\;

    \If{the  PB-OSD stopping criterion with threshold $P_{\rm suc}$ is satisfied}{
        \Return $\hat{\mathbf c}$.\;
    }

    \uIf{$|\mathcal M(\mathbf s_t)|=2$}{
        Select the preferred action $\hat a_t$ by \eqref{eq:dfs_policy_action}, and let $a_t^{\rm alt}$ be the other legal action.\;
        Push $f(\mathbf s_t,a_t^{\rm alt})$ and then $f(\mathbf s_t,\hat a_t)$ onto $\mathcal S_{\rm DFS}$.\tcp*{preferred child is popped first}
    }
    \ElseIf{$|\mathcal M(\mathbf s_t)|=1$}{
        Let $a_t$ be the only legal action and push $f(\mathbf s_t,a_t)$ onto $\mathcal S_{\rm DFS}$.\;
    }
}
\Return $\hat{\mathbf c}$.\;
\end{algorithm}

\section{Complexity Analysis}
\label{sec:complexity}
We compare the complexity of conventional OSD with that of Policy-OSD. Let $N_{\mathrm{OSD}}\leq M_m$ be the number of TEPs checked by order-$m$ OSD as in Section~\ref{sec::osd}, and let $N_{\mathrm{prop}}\leq M$ be the number checked by Policy-OSD as in Section~\ref{sec:online_decoding}.
Each visited TEP incurs a per-candidate cost $C_{\mathrm{cand}}$ for re-encoding, distance evaluation, best-candidate update, and stopping-rule checking. With systematic re-encoding, this cost is \gray{}\blue{$C_{\mathrm{cand}}=\mathcal O\bigl(k(n-k)\bigr)$.}
The reliability sorting \gray{}\blue{and GE costs are $C_{\mathrm{ro}}=\mathcal O(n\log n)$ and $C_{\mathrm{elim}}(n,k)=\mathcal O\bigl(n\min(k,n-k)^2\bigr)$, respectively}~\cite{yue2021revisit}\gray{}\blue{.}
During policy-guided DFS, the policy is queried only at branching states. Let  $N_{\mathrm{nn}}$ be the number of policy calls, so that the neural-query ratio is \gray{}\blue{$\rho_{\mathrm{nn}}=N_{\mathrm{nn}}/N_{\mathrm{prop}}$.}
Empirically, $\rho_{\mathrm{nn}}\approx 0.27$ for the $k=30$ codes at $m=4$, i.e., roughly one policy call per $3.7$ visited states. This ratio depends mainly on the TEP tree, which is fixed by $k$ and $m$, and is therefore stable across block lengths.

\iffalse
\begin{table}[h]
    \centering
    \caption{Empirical neural-query frequency in the current low-rate pipeline (\(m=4\)).}
    \label{tab:nn_query_freq}
    \setlength{\tabcolsep}{4pt}
    \renewcommand{\arraystretch}{1.05}
    \scriptsize
    \begin{tabular}{l|c|c}
    \hline
    \textbf{Setup} & \(\rho_{\mathrm{nn}}=N_{\mathrm{nn}}/N_{\mathrm{step}}\) & \textbf{Steps per call} \\
    \hline
    \((64,30)\) shared DFS  & \(0.270{\sim}0.273\) & \(3.67{\sim}3.70\) \\
    \end{tabular}
\end{table}
\fi

\subsection{\gblue{OSD Complexity and Order Reduction}}
\label{sec:complexity_osd}

Order-$m$ OSD performs reliability sorting and GE, and then checks candidates in ascending weight order until termination. Its complexity is
\begin{equation}
C_{\mathrm{OSD}}
=\mathcal O\!\left(
 C_{\mathrm{ro}}
 +C_{\mathrm{elim}}(n,k)
 +N_{\mathrm{OSD}}C_{\mathrm{cand}}
\right).
\label{eq:C_OSD}
\end{equation}
In the worst case, $N_{\mathrm{OSD}}=M_m=\mathcal O(k^m)$, and early stopping reduces $N_{\mathrm{OSD}}$ once the first candidates are reliable.

\gblue{MRB refinement reduces $M_m$ by permitting a lower decoding order. For $k=30$, reducing the  order from four to two reduces the complete budget from \gray{}\blue{$M_4=\sum_{w=0}^{4}\binom{30}{w}=31{,}931$ to $M_2=\sum_{w=0}^{2}\binom{30}{w}=466$,}
a $98.54\%$ reduction. The online MRB selector adds at most $H$ rounds of exchange scoring, whose cost is polynomial in $n$ and $k$ and is given in Section~\ref{sec:complexity_proposed}, and does not change the combinatorial dependence on decoding order.}

\subsection{Proposed Policy-Guided OSD}
\label{sec:complexity_proposed}

{{\color[rgb]{0,0,0}Policy-OSD adds at most $H$ MRB-refinement steps and GNN-guided DFS to conventional OSD preprocessing. At step $q$, the selector scores $N_{\mathrm{ex}}^{(q)}\leq k(n-k)$ legal exchanges.

For a legal exchange $a=(b_{q,j},v)$, \gray{}\blue{the two zero-TEP candidates differ by at most row $j$ of $\mathbf G'_B$,}
\begin{equation}
\gray{}\blue{\mathbf c_0(B')=\mathbf c_0(B)\oplus \zeta_a\,\pi_B^{-1}\bigl([\mathbf G'_B]_{j,:}\bigr),}
\label{eq:mrb_metric_pivot}
\end{equation}
\blue{where $\zeta_a\in\{0,1\}$ equals one if and only if $[\mathbf c_0(B)]_v$ differs from the hard decision of $r_v$.} This update avoids re-encoding each candidate, giving a per-exchange feature cost $C_{\mathrm{feat}}^{\mathrm{MRB}}=\mathcal O(n)$. Shared feature preparation costs $\mathcal O(kn)$ per step, with reliability ranks reused from preprocessing. \textcolor[rgb]{0,0,0}{By \eqref{eq:mrb_metric_pivot}, each exchange candidate is either $\mathbf c_0(B)$ or one of at most $k$ distinct order-one candidates on $B$, giving an upper bound of $Hk$ additional order-one candidates per block. Their metric-evaluation cost is included in $C_{\mathrm{feat}}^{\mathrm{MRB}}$ and hence in $C_{\mathrm{MRB}}$ in \eqref{eq:C_mrb}. The search-path count $N_{\mathrm{prop}}$ measures candidate evaluations during the subsequent TEP traversal.}

For the MRB selector, let \gray{}\blue{$h_{\rm M}$} denote its maximum hidden width. With the fixed feature dimensions and network depths in Section~\ref{sec:mrb_selector_design}, the per-exchange network cost is \gray{}\blue{$C_{\mathrm{mrb\mbox{-}net}}=\mathcal O(h_{\rm M}^2+kh_{\rm M})$, where the $kh_{\rm M}$ term comes from the mean embedding $\bar{\mathbf h}^{\rm p}_{q,a}$ in \eqref{eq:sel_embed}.}
\gray{}\blue{The} shared position encoding, pooling, and the \texttt{STOP} readout cost \gray{}\blue{$C_{\mathrm{shared}}=\mathcal O(kh_{\rm M}^2)$ per step.}
Retaining full GE after each selected exchange, the refinement cost is
\begin{equation}
\begin{aligned}
C_{\mathrm{MRB}}=&\mathcal O\Bigl(H C_{\mathrm{elim}}(n,k)\\
&+\!\sum_{q=0}^{H-1}\!\Bigl[kn\!+\!C_{\mathrm{shared}}\!+\!N_{\mathrm{ex}}^{(q)}
\bigl(C_{\mathrm{feat}}^{\mathrm{MRB}}\!+\!C_{\mathrm{mrb\mbox{-}net}}\bigr)\Bigr]\Bigr).
\end{aligned}
\label{eq:C_mrb}
\end{equation}
MCTS simulations and their OSD evaluations occur only offline.}} For the GNN policy, the number of edges of $\mathcal G_{\mathbf r}$ is $|\mathcal E|=\mathcal O(kn)$, since $\mathbf P'$ is dense. One GNN policy call costs
\begin{equation}
C_{\text{gnn-call}}
=\mathcal{O}\!\left(
\Lambda\!\left(|\mathcal E|h^2+(k+n)h^2\right)
\right),
\label{eq:gnn_call_main}
\end{equation}
where $h$ \gray{} denotes the GNN hidden width and $\Lambda$ is the number of message-passing layers in \eqref{eq:gnn_update_code} and \eqref{eq:gnn_update_info}. The signed-distance normalization in \eqref{eq:gnn_distnorm} adds $\mathcal O(n)$ work and does not change the dominant order. Therefore,
\begin{equation}
\begin{aligned}
C_{\mathrm{prop}}
&\!=\!\mathcal O\!\Bigl(\!
 C_{\mathrm{ro}}\!+\!\gblue{C_{\mathrm{MRB}}\!+\!}C_{\mathrm{elim}}(n,k)
\\
&\qquad{}+N_{\mathrm{prop}}\bigl(C_{\mathrm{cand}}
\!+\!\rho_{\mathrm{nn}}C_{\text{gnn-call}}\bigr)\!
\Bigr).
\end{aligned}
\label{eq:C_proposed}
\end{equation}
Compared with \eqref{eq:C_OSD},  $N_{\mathrm{OSD}}$ is replaced by  $N_{\mathrm{prop}}$, at the price of $C_{\mathrm{MRB}}$ and the per-candidate policy overhead $\rho_{\mathrm{nn}}C_{\text{gnn-call}}$.

The TEP tree gives a lower bound on the  number of visited states when decoding stops at the target TEP. Let the target support be $\mathcal Z_{\mathbf e^\star}=\{z_1,z_2,\ldots,z_\ell\}$ with $0\le z_1<z_2<\cdots<z_\ell<k$. The unique root-to-target path contains exactly
\begin{equation}
L_{\min}(\mathbf e^\star)=\sum_{i=1}^{\ell}(k-z_i)
\label{eq:target_path_lower_bound}
\end{equation}
transitions, hence $N_{\mathrm{prop}}\geq L_{\min}(\mathbf e^\star)+1$. A learned policy cannot shorten the tree path itself, but it can steer DFS toward the target so that $N_{\mathrm{prop}}$ approaches this lower bound.

\section{Experiments and Results} \label{sec:results}
\subsection{Experimental Setup}
\label{sec:setup}

\gblue{We evaluate Policy-OSD on the \gray{}\blue{$(64,30)$ and $(128,64)$ extended BCH (eBCH) codes and a $(128,30)$ code} under BPSK modulation over AWGN channels. \gray{}\blue{The $(128,30)$ code is obtained by appending $64$ parity bits to the $(64,30)$ eBCH code, i.e., $\mathbf G=[\mathbf G_{64,30}\mid\mathbf P]$, where $\mathbf G_{64,30}$ is the generator matrix of the $(64,30)$ code and the $30\times64$ matrix $\mathbf P$ is drawn once, uniformly at random, and kept fixed throughout. Its minimum distance is thus at least that of the $(64,30)$ code.} \textcolor[rgb]{0,0,0}{The BLER evaluations} use up to $100{,}000$ blocks \blue{of uniformly random codewords} per SNR, with $0.5$-dB spacing over $0$--$10$ dB for $(64,30)$ and $(128,64)$, and $-2$--$8$ dB for $(128,30)$. The GNN policy and the MRB selector are trained on the $(64,30)$ and $(128,64)$ codes, and the networks trained on $(64,30)$ are applied to $(128,30)$ without retraining. Table~\ref{tab:mrb_parameters} lists the training and evaluation settings. Three decoders are compared with conventional OSD. Refined-MRB OSD uses the MRB selector with conventional TEP enumeration, the GNN decoder uses the GNN policy on the conventional MRB, and Policy-OSD uses both.}

\orange{The $(64,30)$ and $(128,64)$ GNNs use $\Lambda=3$ layers, width $h=256$, and the sampling procedure in Section~\ref{sec:policy_training}\gray{}\blue{, and the $(128,30)$ code} reuses the $(64,30)$ network. Training uses AdamW (initial learning rate $10^{-3}$, weight decay $10^{-4}$), with batch sizes of $512$ and $128$ branching states, respectively.}

\textcolor[rgb]{0,0,0}{All decoders use a common stopping threshold $P_{\rm suc}=0.999$ for all codes and SNRs in the performance and timing evaluations, with the checked-TEP limits specified below.}

\gblue{The MRB selector is trained by Algorithm~\ref{alg:mrb_mcts} on offline samples \gray{}\blue{of uniformly random codewords}, with the settings in Table~\ref{tab:mrb_parameters}. Sample partitions and feature normalization are fixed across rounds.
\gray{} During search, PUCT-score ties favor \texttt{STOP}, and visit-count ties are resolved by $Q$ and then \texttt{STOP}.}

\begin{figure*}[!tbp]
\centering
\includegraphics[width=0.98\textwidth,trim=0bp 7bp 0bp 0bp,clip]{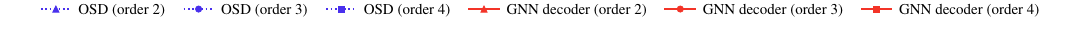}\par
\begin{subfigure}[t]{0.33\textwidth}
\centering
\includegraphics[width=\linewidth,trim=5bp 4bp 0bp 3bp,clip]{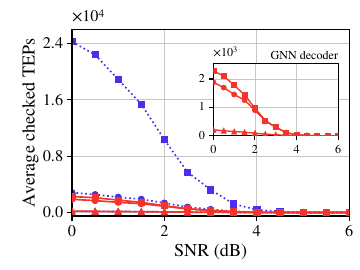}
\par\subcaption{$(64,30)$}
\end{subfigure}\hfill%
\begin{subfigure}[t]{0.33\textwidth}
\centering
\includegraphics[width=\linewidth,trim=5bp 4bp 0bp 3bp,clip]{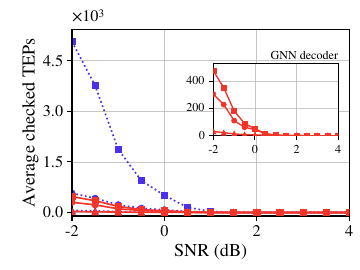}
\par\subcaption{$(128,30)$}
\end{subfigure}\hfill%
\begin{subfigure}[t]{0.33\textwidth}
\centering
\includegraphics[width=\linewidth,trim=5bp 4bp 0bp 3bp,clip]{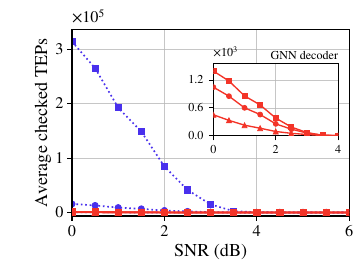}
\par\subcaption{$(128,64)$}\label{fig:12864-gnn-checked}
\end{subfigure}
\caption{\textcolor[rgb]{0,0,0}{Average checked TEPs of the GNN decoder and conventional OSD at orders two, three, and four.}}
\label{fig:gnn-step-results}
\end{figure*}

\gblue{The refinement comparisons use order-four OSD as
the baseline, while Refined-MRB OSD and Policy-OSD decode at order two for
$k=30$ and order three for $(128,64)$. \textcolor[rgb]{0,0,0}{The checked-TEP results in Figs.~\ref{fig:gnn-step-results} and~\ref{fig:combined-mrb-gnn-results} use $3{,}000$ blocks per SNR. The GNN decoder and Policy-OSD use the checked-TEP budget $M=\min\{3{,}000,M_m\}$. Policy-OSD uses the refined basis and the corresponding lower order at every SNR in these checked-TEP comparisons. The timing implementation uses the lower order inside $\Gamma_{\rm M}$ and order four outside (Section~\ref{sec:online_mrb}).} Decoding time is measured one block at a time over
$1{,}000$ blocks per SNR for $k=30$ and $3{,}000$ for
$(128,64)$, on an Intel Core Ultra 7 265 CPU and an
NVIDIA GeForce RTX 5090 GPU.}

\begin{table}[t]
\centering
\caption{\gblue{Training and evaluation settings.}}
\footnotesize
\setlength{\tabcolsep}{3pt}
\gblue{\begin{tabularx}{\columnwidth}{|>{\raggedright\arraybackslash}p{0.62\columnwidth}|>{\raggedright\arraybackslash}X|}
\hline
\textbf{Parameter} & \textbf{Value}\\ \hline
\multicolumn{2}{|c|}{MRB selector training (Algorithm~\ref{alg:mrb_mcts})}\\ \hline
Rounds $L_{\rm M}$ & $2$\\ \hline
Offline samples per round & \orange{$40{,}000$ total; $10{,}000$ at each of $0,1,2,3$ dB}\\ \hline
Simulations per offline sample $K_{\rm MRB}$ & $3{,}000$\\ \hline
Maximum exchange depth $H$ & $2$\\ \hline
$c_{\rm puct}$, $\tau_v$ & $0.5$, $0.5$\\ \hline
Reward OSD order, $k=30$ / $k=64$ & $2$ / $3$\\ \hline
PB-OSD threshold $P_{\rm suc}$ in the reward & $0.99$\\ \hline
Optimizer & AdamW, learning rate $2\times10^{-4}$, batch size $4$\\ \hline
Epochs per round / early-stopping patience & $\le 80$ / $15$\\ \hline
Selector parameters & \orange{$57{,}474$}\\ \hline
\multicolumn{2}{|c|}{Evaluation}\\ \hline
Orders (OSD / refined), $k=30$ & $4$ / $2$\\ \hline
Orders (OSD / refined), $k=64$ & $4$ / $3$\\ \hline
Complete TEP budgets (OSD / refined), $k=30$ & $31{,}931$ / $466$\\ \hline
Complete TEP budgets (OSD / refined), $k=64$ & $679{,}121$ / $43{,}745$\\ \hline
GNN checked-TEP cap, $(128,64)$ & $3{,}000$\\ \hline
\orange{Activation interval $\Gamma_{\rm M}$, $(128,64)$} & \orange{$[0,2.5]$ dB}\\ \hline
\orange{Activation interval $\Gamma_{\rm M}$, $(64,30)$} & \orange{$[0,2.5]$ dB}\\ \hline
\orange{Activation interval $\Gamma_{\rm M}$, $(128,30)$} & \orange{$[-2,-0.5]$ dB}\\ \hline
Test blocks per SNR & up to $100{,}000$\\ \hline
Timing blocks per SNR, $k=30$ / $k=64$ & $1{,}000$ / $3{,}000$\\ \hline
\end{tabularx}}
\label{tab:mrb_parameters}
\end{table}

\subsection{MCTS-Guided MRB-Refinement Results}
\label{sec:results_mrb}
\raggedbottom
\captionsetup[figure]{skip=2pt}
\captionsetup[subfigure]{skip=1pt}
\setlength{\dbltextfloatsep}{6pt plus 2pt minus 2pt}
\setlength{\dblfloatsep}{4pt plus 2pt minus 2pt}

\begin{figure}[!t]
\centering
\includegraphics[width=0.70\columnwidth,trim=6bp 8bp 0bp 0bp,clip]{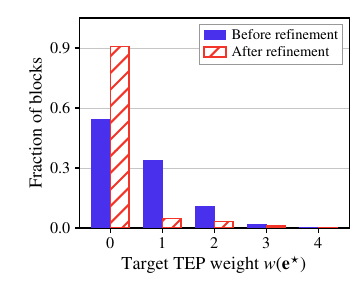}
\caption{\orange{Target-TEP weight distribution before and after MRB refinement for $(64,30)$ at $1$~dB.}}
\label{fig:mrb-target-weight}
\end{figure}

\begin{figure}[!t]
\centering
\includegraphics[width=0.70\columnwidth,trim=6bp 12bp 0bp 0bp,clip]{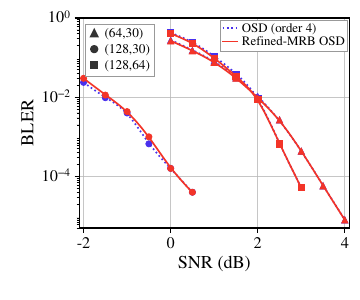}
\caption{\orange{BLER of conventional OSD (order 4) and Refined-MRB OSD, at order two for $k=30$ and order three for $(128,64)$.}}
\label{fig:mrb-order2-bler-results}
\end{figure}

\begin{figure*}[!t]
\centering
\includegraphics[width=0.98\textwidth,trim=0bp 7bp 0bp 0bp,clip]{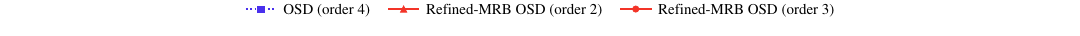}\par
\begin{subfigure}{0.33\textwidth}
\includegraphics[width=\linewidth,trim=5bp 4bp 0bp 3bp,clip]{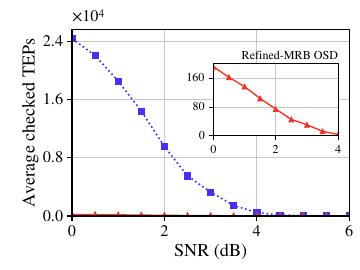}
\par\subcaption{$(64,30)$}\label{fig:mrb-order2-checked-6430}
\end{subfigure}\hfill%
\begin{subfigure}{0.33\textwidth}
\includegraphics[width=\linewidth,trim=5bp 4bp 0bp 3bp,clip]{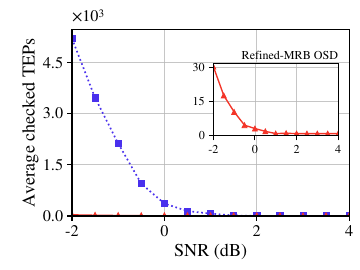}
\par\subcaption{$(128,30)$}\label{fig:mrb-order2-checked-12830}
\end{subfigure}\hfill%
\begin{subfigure}{0.33\textwidth}
\includegraphics[width=\linewidth,trim=5bp 4bp 0bp 3bp,clip]{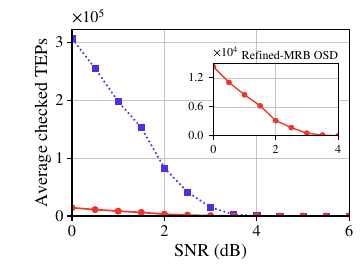}
\par\subcaption{$(128,64)$}\label{fig:mrb-checked-12864}
\end{subfigure}
\caption{\gblue{Average checked TEPs of conventional OSD (order 4) and Refined-MRB OSD, at order two for $k=30$ and order three for $(128,64)$.}}
\label{fig:mrb-order2-checked-results}
\end{figure*}

\begin{figure*}[!tbp]
\centering
\includegraphics[width=0.98\textwidth,trim=0bp 7bp 0bp 0bp,clip]{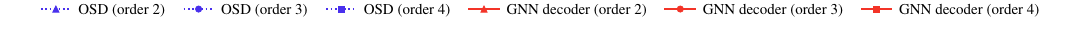}\par
\begin{subfigure}[t]{0.33\textwidth}
\centering
\includegraphics[width=\linewidth,trim=5bp 4bp 0bp 12bp,clip]{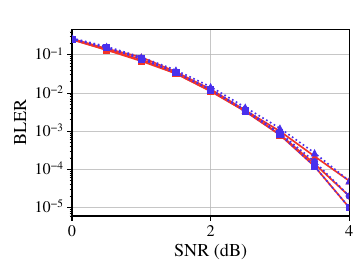}
\par\subcaption{$(64,30)$}
\end{subfigure}\hfill%
\begin{subfigure}[t]{0.33\textwidth}
\centering
\includegraphics[width=\linewidth,trim=5bp 4bp 0bp 12bp,clip]{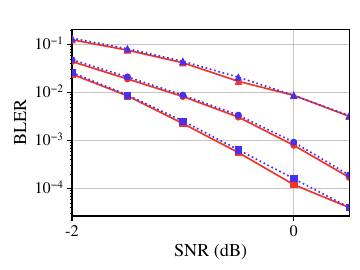}
\par\subcaption{$(128,30)$}
\end{subfigure}\hfill%
\begin{subfigure}[t]{0.33\textwidth}
\centering
\includegraphics[width=\linewidth,trim=5bp 4bp 0bp 12bp,clip]{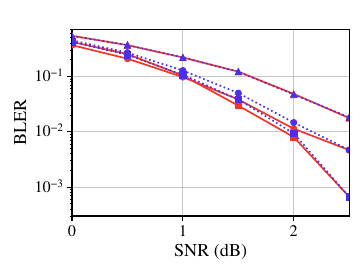}
\par\subcaption{$(128,64)$}\label{fig:12864-gnn-bler}
\end{subfigure}
\caption{\gblue{BLER of the  GNN decoder and conventional OSD at orders two, three, and four for all three codes.}}
\label{fig:gnn-bler-results}
\end{figure*}

\gblue{We first isolate the effect of MRB refinement by disabling the GNN policy, so that TEPs on the refined MRB are enumerated in the conventional order.} \orange{Figure~\ref{fig:mrb-target-weight} \gray{}\blue{shows the target-TEP weight of} 3,000 paired $(64,30)$ blocks at $1$~dB, with a common order-four OSD reference for both bases. \gray{}\blue{Refinement raises the fraction of blocks whose target TEP is the all-zero pattern from $54.2\%$ to $90.7\%$, and the fraction with $w(\mathbf e^\star)\leq2$, which the refined decoder at order two can reach, from $98.2\%$ to $98.9\%$.}} \gblue{Figure~\ref{fig:mrb-order2-bler-results} compares conventional OSD (order 4) with Refined-MRB OSD for all three codes. The BLER curves remain close over the displayed SNR ranges, so MRB refinement permits a lower decoding order at comparable BLER.}

\begin{figure}[!htbp]
\centering
\includegraphics[width=0.70\columnwidth,trim=6bp 12bp 0bp 0bp,clip]{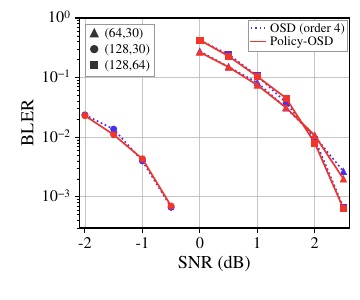}
\caption{\textcolor[rgb]{0,0,0}{BLER of conventional OSD (order 4) and Policy-OSD, at order two for $k=30$ and order three for $(128,64)$.}}
\label{fig:policy-osd-bler-results}
\end{figure}

\gblue{The corresponding complexity results in Fig.~\ref{fig:mrb-order2-checked-results} show a common trend. MRB refinement substantially reduces the average number of checked TEPs in the low-to-medium SNR region. At the lowest evaluated SNR of each code, the average count decreases from approximately $24{,}256$ to $192$, from $5{,}206$ to about $31$, and from $3.07\times10^5$ to $1.43\times10^4$ \orange{for $(64,30)$ at $0$~dB, $(128,30)$ at $-2$~dB, and $(128,64)$ at $0$~dB, respectively.} \textcolor[rgb]{0,0,0}{The selector-work bound in Section~\ref{sec:complexity_proposed} is $Hk=60$, $60$, and $128$ additional order-one candidates per block for the three codes, respectively ($H=2$).} These reductions reflect the smaller enumeration budgets and the earlier recovery of the reference codeword on the refined bases. As SNR increases, early stopping reduces the search cost of both decoders, and the separation between their curves narrows.}

\subsection{Supervised GNN-Policy Results}
\label{sec:results_gnn}

\textcolor[rgb]{0,0,0}{We next evaluate the GNN policy on the conventional MRB. Figures~\ref{fig:gnn-bler-results} and~\ref{fig:gnn-step-results} compare its BLER and checked-TEP counts with conventional OSD at orders two, three, and four.}

\begin{figure*}[!tbp]
\centering
\includegraphics[width=0.98\textwidth,trim=0bp 7bp 0bp 0bp,clip]{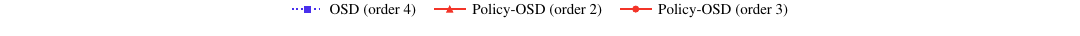}\par
\begin{subfigure}[t]{0.33\textwidth}
\centering
\includegraphics[width=\linewidth,trim=5bp 4bp 0bp 3bp,clip]{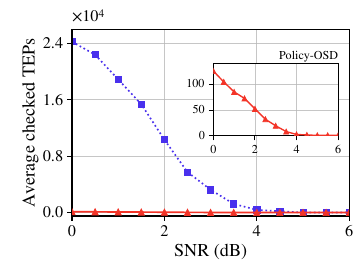}
\par\subcaption{$(64,30)$}
\end{subfigure}\hfill%
\begin{subfigure}[t]{0.33\textwidth}
\centering
\includegraphics[width=\linewidth,trim=5bp 4bp 0bp 3bp,clip]{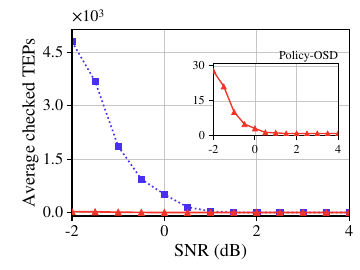}
\par\subcaption{$(128,30)$}
\end{subfigure}\hfill%
\begin{subfigure}[t]{0.33\textwidth}
\centering
\includegraphics[width=\linewidth,trim=5bp 4bp 0bp 3bp,clip]{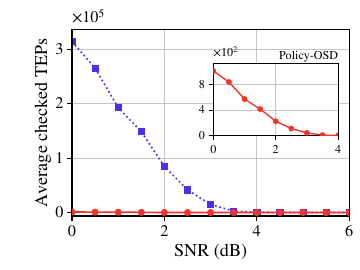}
\par\subcaption{$(128,64)$}\label{fig:12864-refined-checked}
\end{subfigure}
\caption{\textcolor[rgb]{0,0,0}{Average checked TEPs of conventional OSD (order 4) and Policy-OSD. Policy-OSD uses order two for $k=30$ and order three for $(128,64)$ at all displayed SNRs.}}
\label{fig:combined-mrb-gnn-results}
\end{figure*}

\begin{figure*}[!tbp]
\centering
\includegraphics[width=0.98\textwidth,trim=0bp 7bp 0bp 0bp,clip]{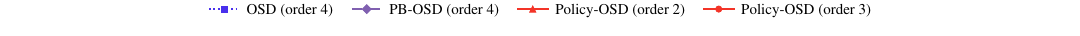}\par
\begin{subfigure}{0.33\textwidth}
\includegraphics[width=\linewidth,trim=5bp 4bp 0bp 12bp,clip]{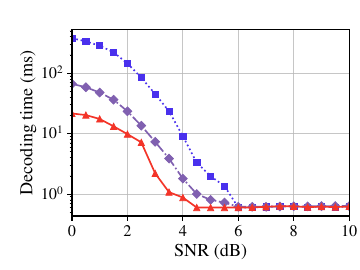}
\par\subcaption{$(64,30)$}
\end{subfigure}\hfill%
\begin{subfigure}{0.33\textwidth}
\includegraphics[width=\linewidth,trim=5bp 4bp 0bp 12bp,clip]{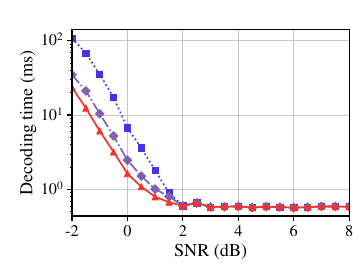}
\par\subcaption{$(128,30)$}
\end{subfigure}\hfill%
\begin{subfigure}{0.33\textwidth}
\includegraphics[width=\linewidth,trim=5bp 4bp 0bp 12bp,clip]{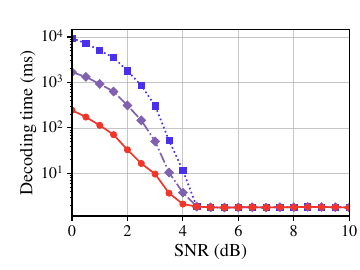}
\par\subcaption{$(128,64)$}
\end{subfigure}
\caption{\gblue{Decoding time of Policy-OSD and conventional OSD (order 4). Policy-OSD uses order two for $k=30$ and order three for $(128,64)$\blue{\ inside $\Gamma_{\rm M}$, and order four outside}.}}
\label{fig:gnn-time}
\end{figure*}

\textcolor[rgb]{0,0,0}{Figure~\ref{fig:gnn-step-results} shows the checked-TEP reductions under the specified search budgets. The complete candidate list grows rapidly with decoding order, increasing the potential cost of conventional enumeration. This dependence is visible in the separation between the OSD curves, especially at low SNR. The GNN policy prioritizes branches using the received observation and the sample-dependent generator matrix, while the search budget bounds the number of candidate evaluations. Under this budgeted traversal, the reductions are most pronounced at orders three and four. The order-two curves are closer, particularly for $(64,30)$, whose smaller candidate list offers less scope for absolute savings. As SNR increases, both methods increasingly terminate on the first few candidates, bringing their average counts toward one checked TEP.}

\subsection{Policy-OSD Results}
\label{sec:results_combined}

\gblue{We now evaluate Policy-OSD, which applies the GNN policy to the refined MRB.} \textcolor[rgb]{0,0,0}{Figure~\ref{fig:policy-osd-bler-results} shows that Policy-OSD closely follows the order-four OSD BLER curves over the displayed SNR ranges, using order two for $k=30$ and order three for $(128,64)$.}

\textcolor[rgb]{0,0,0}{Figure~\ref{fig:combined-mrb-gnn-results} shows the checked-TEP counts for all three codes. MRB refinement shifts the target-TEP distribution toward lower weights, as illustrated in Fig.~\ref{fig:mrb-target-weight}, supporting decoding at a lower order. The GNN policy then guides traversal within the resulting TEP tree. With these two components and the specified search budgets, Policy-OSD checks substantially fewer TEPs than conventional order-four OSD in the low-to-medium SNR region. For $(64,30)$ at $0$~dB, the average number of checked TEPs falls from $24{,}256$ to $125.83$. The insets show the remaining Policy-OSD search cost and its decline with SNR for each code. At high SNR, the first few candidates increasingly satisfy the stopping criterion, and the average counts approach one checked TEP.}

\begin{figure}[!htbp]
\centering
\includegraphics[width=0.70\columnwidth,trim=6bp 10bp 0bp 0bp,clip]{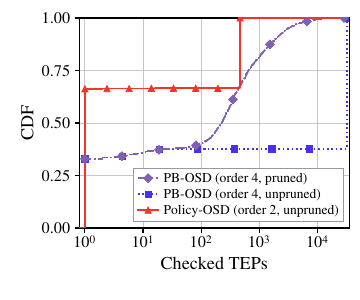}
\caption{\textcolor[rgb]{0,0,0}{Checked-TEP CDF of order-four PB-OSD (with and without pruning) and unpruned order-two Policy-OSD for $(64,30)$ at $1$~dB, with $P_{\rm suc}=0.999$.}}
\label{fig:policy-tep-cdf}
\end{figure}

\gblue{Figure~\ref{fig:gnn-time} evaluates how these search reductions translate into decoding time. Across all three codes, Policy-OSD has lower latency than conventional order-four OSD in the low-to-medium SNR region, where candidate evaluation accounts for a substantial part of the decoding cost. As SNR increases, fewer candidates are checked and fixed preprocessing and inference costs become more prominent. Bypassing the selector outside $\Gamma_{\rm M}$\blue{\ and returning to order four}, as described in Section~\ref{sec:online_mrb}, limits its overhead in this regime. \gray{}}

\textcolor[rgb]{0,0,0}{Figure~\ref{fig:policy-tep-cdf} compares unpruned and pruned order-four PB-OSD with unpruned order-two Policy-OSD over all $3{,}000$ paired blocks at $1$~dB, with $P_{\rm suc}=0.999$. Their mean checked-TEP counts are $19{,}904.49$, $728.01$, and $156.62$, respectively. Policy-OSD checks $78.5\%$ fewer TEPs than pruned PB-OSD on average, reflecting the combined effects of MRB refinement, order reduction, and policy-guided traversal. The effective Policy-OSD budget is $M=\min\{3{,}000,466\}=466$.}

\section{Conclusion}\label{sec:conclusion}
\gblue{This paper presented Policy-OSD, combining MRB refinement and GNN-guided TEP traversal trained independently offline. \textcolor[rgb]{0,0,0}{MRB refinement enables order-2 decoding for the $k=30$ codes and order-3 decoding for $(128,64)$ with observed BLER comparable to order-4 OSD over the evaluated SNR ranges. For $(64,30)$ at $0$~dB, the average number of checked TEPs falls from $24{,}256$ for conventional order-4 OSD to $125.83$ for Policy-OSD. The latency-oriented implementation bypasses refinement at high SNR.}}

\bibliographystyle{IEEEtran}

\FloatBarrier
\bibliography{ref}

\end{document}